\documentclass[sigconf]{acmart}

\AtBeginDocument{%
  }

\copyrightyear{2027}
\acmYear{2027}
\setcopyright{cc}
\setcctype{by}
\acmConference[WSDM '27]{Proceedings of the Twentieth ACM International Conference on Web Search and Data Mining}{February 15--19, 2027}{Hong Kong, China}
\acmBooktitle{Proceedings of the Twentieth ACM International Conference on Web Search and Data Mining (WSDM '27), February 15--19, 2027, Hong Kong, China}
\acmDOI{10.1145/3862322.3863631}
\acmISBN{979-8-4007-3117-4/2027/02}

\usepackage{enumitem}
\usepackage{pifont}
\makeatletter
\@ifundefined{KV@Gin@artifact}{\define@key{Gin}{artifact}[true]{}}{}
\makeatother

\newtheoremstyle{propertystyle}
  {3pt}%
  {3pt}%
  {\itshape}%
  {0pt}%
  {\bfseries}%
  {.}%
  {0.5em}%
  {}%

\theoremstyle{propertystyle}

\newtheorem{property}{Property}[section]
\newtheorem{theorem}{Theorem}[section]
\newtheorem{lemma}[theorem]{Lemma}
\newtheorem{proposition}[theorem]{Proposition}
\newtheorem{corollary}[theorem]{Corollary}
\newtheorem{assumption}[theorem]{Assumption}

\begin{document}

\title{Directed Upstream Learning: Steering Auxiliary Models for Frozen Recommenders}

\author{Weiqing He}
\authornote{Work done while at Meta.}
\email{weiqingh@sas.upenn.edu}
\affiliation{%
  \institution{University of Pennsylvania}
  \city{Philadelphia}
  \country{USA}
}

\author{Yassine Abbahaddou}
\email{abbahaddy@meta.com}
\affiliation{%
  \institution{Meta}
  \city{Menlo Park}
  \country{USA}
}

\author{Siyuan Gao}
\email{siyuangao@meta.com}
\affiliation{%
  \institution{Meta}
  \city{Menlo Park}
  \country{USA}
}

\author{Kun Han}
\email{hankun@meta.com}
\affiliation{%
  \institution{Meta}
  \city{Menlo Park}
  \country{USA}
}

\author{Jiaxiang Li}
\authornotemark[2]
\email{jasonjx@meta.com}
\affiliation{%
  \institution{Virginia Polytechnic Institute and State University}
  \city{Blacksburg}
  \country{USA}
}

\author{Xiangjun Fan}
\email{maxfan@meta.com}
\affiliation{%
  \institution{Meta}
  \city{Menlo Park}
  \country{USA}
}

\author{Fuchun Peng}
\email{fuchunpeng@meta.com}
\affiliation{%
  \institution{Meta}
  \city{Menlo Park}
  \country{USA}
}

\author{Bojian Hou}
\authornote{Corresponding authors.}
\email{bojianhou@meta.com}
\affiliation{%
  \institution{Meta}
  \city{Menlo Park}
  \country{USA}
}

\author{Yi Yang}
\authornotemark[3]
\email{yiyangnlp@meta.com}
\affiliation{%
  \institution{Meta}
  \city{Menlo Park}
  \country{USA}
}

\renewcommand{\shortauthors}{Weiqing He et al.}

\begin{abstract}

Mature recommendation systems rely on serving-critical rankers that are costly or risky to retrain. We study the reverse of the usual adaptation problem: the downstream ranker stays frozen, while an independently developed upstream is adapted to complement it through a lightweight additive interface. Fine-tuning the upstream on the recommendation objective is the natural solution, but we find that it over-specializes the upstream into a ranker-specific correction, erasing decodable semantics, distorting representation geometry, and yielding unstable gains. \textbf{Directed Upstream Learning (DUL)} instead uses recommendation supervision as the direction of adaptation, while a semantic anchor keeps the upstream's own task solvable and a geometric anchor limits drift from the pretrained geometry. Across four frozen downstream architectures and thirteen datasets spanning 2K to 2M users, DUL improves the downstream-only baseline in all 52 settings and outperforms direct fine-tuning in 45, while better preserving decodability and pretrained structure. It generalizes across image encoders and a behavior-graph upstream, and transfers to unseen content targets, other frozen downstreams, and additive composition.

\end{abstract}



\maketitle
\section{Introduction}
\label{sec: intro}
\begin{figure*}[t]
  \centering
  \begin{minipage}[b]{0.58\textwidth}
    \centering
    \includegraphics[width=\linewidth]{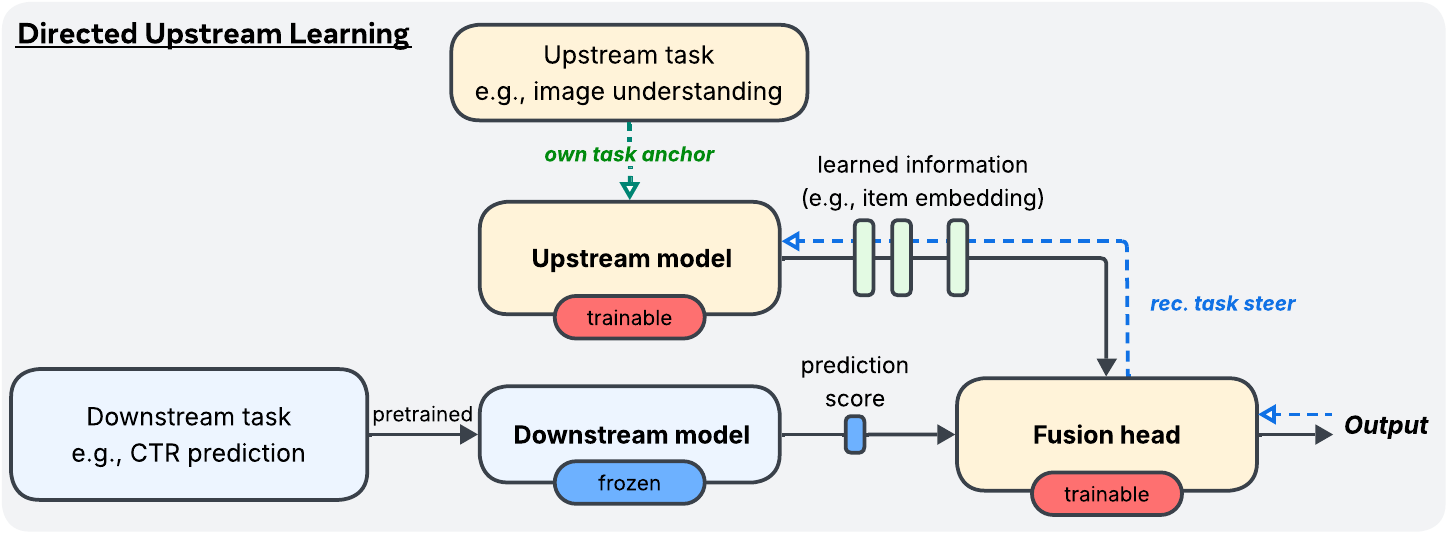}
  \end{minipage}\hspace{0.2cm}
  \begin{minipage}[b]{0.38\textwidth}
    \centering
    \includegraphics[width=\linewidth]{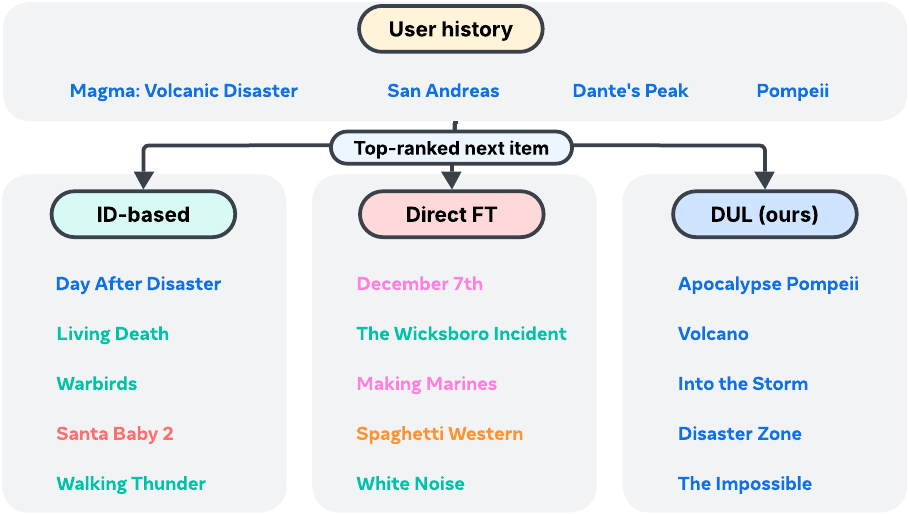}
  \end{minipage}
  \caption{\textbf{DUL overview and qualitative effect.} \textbf{(a)} A pretrained upstream produces an auxiliary representation, while a frozen downstream produces a prediction score. A trainable fusion head combines both signals. The upstream's own task anchors the trainable upstream, while the recommendation objective steers it through the fused output. The downstream remains unchanged. \textbf{(b)} Top-5 next-item predictions on Amazon Movies for a user history centered on disaster movies (marked in blue). The frozen ID-based ranker returns a content-mixed list, while direct fine-tuning with recommendation supervision alone produces largely off-theme predictions. DUL instead ranks a coherent set of disaster-related movies (highlighted in blue). Different background colors indicate different movie genres.}
  \Description{Panel (a) shows a trainable upstream and fusion head attached to a frozen downstream model. The upstream task anchors the upstream model, and the recommendation task steers it. Panel (b) compares top-5 next-item predictions for a user whose history centers on disaster movies. DUL ranks a coherent set of disaster-related movies, unlike the frozen ID-based ranker and direct fine-tuning.}
  \label{fig:overview}
\end{figure*}

Modern recommendation and advertising systems often rely on serving-critical downstream rankers that are expensive and risky to modify once deployed. Retraining such models can require substantial computation and validation~\cite{gao2024ppm, zhang2022keep, hou2026kunlun}, and can disrupt calibrated serving pipelines or tightly coupled components such as retrieval and bidding. It is therefore often desirable to keep the deployed ranker unchanged while continuing to improve its top-line recommendation performance.
At the same time, production systems contain independently developed upstream models that capture useful signals not fully exploited by the downstream ranker. These models may encode item content (e.g., cover image, text description), interaction structure, or other auxiliary information~\cite{zhang2022keep,hou2022towards,liu2024retrieval}. Because they are trained for their own objectives, however, their representations are not explicitly optimized to expose the information most useful to a particular frozen ranker. This raises a practical question: \textit{how can an upstream model be adapted so that its signal better complements a fixed downstream ranker}?

Existing approaches do not directly address this setting.
One line jointly trains the upstream and downstream so that the auxiliary signal can directly influence recommendation~\cite{gao2024ppm,han2024enhancing}.
Another line pretrains or reuses auxiliary representations and then adapts or integrates them into a trainable recommendation model through downstream training or lightweight adaptation~\cite{wang2023bert4ctr,ren2024representation,zhang2022keep,hou2022towards,liu2024retrieval,fu2026stream}.
A smaller line of work instead keeps the downstream fixed but learns a post-hoc correction to its output~\cite{li2026posthoc,wang2026probabilistic}.
These methods either modify the downstream or directly optimize a downstream-specific correction. In contrast, we study the reverse problem: the downstream remains frozen, while the upstream representation itself is adapted to provide more complementary signal. The goal is not to train another recommender around the frozen ranker, but to make an existing upstream representation more useful to it.

A natural solution is to fine-tune the upstream directly on the recommendation objective while keeping the downstream ranker fixed.
For user $u$ and candidate item $v$, let $d(u,v)$ be the frozen downstream logit and $r(u,v)$ the upstream score.
We combine them through a lightweight additive interface,
$s(u,v)=d(u,v)+\tau r(u,v)$, where $\tau$ is a learned scale.
Because $d(u,v)$ is fixed, recommendation gradients steer the upstream toward the errors left by the deployed ranker, seemingly making the auxiliary signal exactly complementary to it.
In practice, however, this unconstrained steering can over-specialize the upstream to the observed recommendation objective. The model may discover narrow directions that improve the fused ranking loss while discarding broader structure learned during upstream pretraining. Figure 1(b) illustrates this failure: after direct fine-tuning, a content encoder produces largely off-theme next-item predictions for a user history centered on disaster movies, suggesting substantial loss of pretrained content structure. More broadly, we find that direct fine-tuning can erase decodable upstream semantics, distort representation geometry, and provide unstable recommendation gains across downstream architectures and domains. Thus, the upstream can collapse toward a ranker-specific correction without reliably improving the frozen ranker.

We address this problem with \textbf{Directed Upstream Learning (DUL)} (Figure~\ref{fig:overview}(a)).
DUL keeps the downstream ranker fixed and trains the upstream together with a lightweight fusion head. Recommendation supervision provides the direction of adaptation, steering the upstream toward information that complements the frozen ranker. DUL then constrains this steering with two anchors. A semantic anchor keeps the upstream's own task solvable, preserving information learned during pretraining. However, preserving own-task performance alone does not uniquely constrain the raw representation consumed by the fused score. We therefore introduce a geometric anchor that limits drift from the pretrained representation geometry. Together, the resulting representation can become more complementary to the target ranker without abandoning the broader capability that made the upstream useful in the first place.

We evaluate DUL across two upstream modalities, four main frozen downstream architectures, and thirteen datasets spanning 2K to 2M users. DUL improves the frozen downstream-only baseline in all 52 architecture–domain settings and outperforms direct recommendation fine-tuning in 45 of 52. Unlike direct fine-tuning, DUL maintains high held-out semantic decodability and substantially better preserves pretrained representation structure. The method also generalizes across different image encoders and an additional behavior-graph upstream. Moreover, the resulting representations remain useful beyond the training configuration, transferring to unseen content targets, alternative frozen downstreams, and additive composition with other upstream signals.

These results suggest that direct fine-tuning can over-specialize the upstream and produce brittle gains, whereas constrained steering yields more reliable complementary signal while preserving the upstream representation for reuse. In summary, we make three contributions:

\begin{itemize}[leftmargin=*]
    \item \textbf{Frozen-ranker upstream adaptation.}
    We formulate the problem of adapting independently trained upstream representations to provide complementary signal to a frozen recommender, without retraining the downstream model.

    \item \textbf{Directed Upstream Learning.}
    We show that direct recommendation fine-tuning can over-specialize the upstream, degrading semantic and geometric structure while yielding unstable gains. DUL combines recommendation-driven steering with semantic and geometric anchors to prevent this collapse.

    \item \textbf{Broad empirical validation.}
    We validate DUL across diverse downstream architectures, image encoders, and an additional behavior-graph upstream, showing consistent recommendation gains while preserving decodability and reusability across unseen targets, alternative downstream consumers, and additive composition.
\end{itemize}

\section{Related Work}

\noindent\textbf{Auxiliary and pretrained representations for recommendation.}
Side information has long been used to enrich collaborative recommenders~\cite{wang2019dccr}.
Early methods incorporate visual features, review text~\cite{shang2021joint,li2021deep}, or multimodal content into recommendation models, including VBPR~\cite{he2016vbpr}, DeepCoNN~\cite{zheng2017joint}, MMGCN~\cite{wei2019mmgcn}, and LATTICE~\cite{zhang2021mining}.
More recent work increasingly leverages pretrained models as representation providers.
UniSRec learns transferable text-based representations across recommendation domains~\cite{hou2022towards}; KEEP extracts knowledge from a large super-domain for downstream recommendation~\cite{zhang2022keep}; BERT4CTR combines pretrained textual representations with non-textual features~\cite{wang2023bert4ctr}; and RLMRec aligns LLM-derived semantics with collaborative representations~\cite{ren2024representation}.
Closely related work further adapts pretrained representations for recommendation using lightweight modules.
Adapter4Rec studies adapter-based transfer for content-driven recommenders~\cite{fu2024exploring}, while IISAN and Stresa develop side-adaptation strategies for pretrained multimodal representations~\cite{fu2024iisan,fu2026stream}.
These studies demonstrate the value of adapting auxiliary representations for recommendation.
In contrast, we focus on the setting where the downstream recommender is fixed and training is performed on the upstream model.

\noindent\textbf{Constrained adaptation of pretrained models.}
A broad literature studies how pretrained models can be adapted efficiently to a new task while retaining their existing knowledge.
Parameter-efficient approaches such as adapters, Side-Tuning, and LoRA keep most or all pretrained parameters fixed and introduce lightweight task-specific components~\cite{houlsby2019parameter,zhang2020sidetuning,hu2022lora}, or tune only selected modules~\cite{jin2025finetuning}.
Other methods explicitly constrain changes during adaptation.
Learning without Forgetting uses distillation to retain previous capabilities~\cite{li2016lwf}, elastic weight consolidation protects parameters important to previous tasks~\cite{kirkpatrick2017overcoming}, and L2-SP regularizes fine-tuned parameters toward their pretrained values~\cite{li2018l2sp}.
Moving beyond parameter-level constraints, DELTA regularizes pretrained feature maps~\cite{li2019delta}, while prior analyses have shown that unconstrained fine-tuning can substantially distort useful pretrained features~\cite{kumar2022finetuning}, and alignment can degrade LLM calibration in ways that post-hoc temperature scaling fails to repair across domains~\cite{xiao2025restoring,jin2026beyond}.
Relational knowledge distillation and similarity-preserving distillation further preserve relationships among representations, such as pairwise distances, angles, and similarities~\cite{park2019relational,tung2019similarity}.
DUL is related to this literature in its use of constraints to preserve pretrained representations. Our contribution, however, lies in a frozen-consumer setting, where recommendation supervision adapts the upstream to provide complementary signal to a particular frozen ranker, while the constraints limit over-specialization to that consumer.

\section{Method}
\label{sec:method}

We study how to steer an auxiliary upstream model to improve a frozen downstream recommender through an additive scoring interface.
Because the downstream remains fixed, recommendation supervision can directly adapt the upstream toward information that complements the ranker. However, optimizing this objective without constraints can over-specialize the upstream to the observed recommendation signal and substantially distort the representation learned during upstream pretraining. Directed Upstream Learning (DUL) therefore formulates upstream adaptation as a constrained optimization problem: recommendation performance is the objective, while semantic and geometric preservation restrict the space of acceptable representation changes.

\subsection{Problem Setup}
\label{sec:method_setup}

\noindent\textbf{Downstream model.} Let $D$ denote a pretrained downstream recommender. Given the interaction history $H_u$ of user $u$ and a candidate item $v$, it produces a ranking logit $d(u,v)=D(H_u,v)$. The downstream model is pretrained using the standard objective for its architecture, such as SASRec~\cite{kang2018self} or BERT4Rec~\cite{sun2019bert4rec}. Throughout upstream adaptation, $D$ is kept frozen, so $d(u,v)$ provides a fixed downstream score that the upstream learns to complement.

\noindent\textbf{Upstream model.} We attach a trainable upstream model $E$ that uses an auxiliary source to produce an item representation $\mathbf{z}_v$ and a user representation $\mathbf{h}_u$. We use image content as the running instance. Given the cover image $x_v$ of item $v$, the image encoder produces $\mathbf{z}_v=E(x_v)$. We obtain $\mathbf{h}_u$ by averaging the normalized item representations in the user's history,
\[
\mathbf{h}_u = \frac{1}{|H_u|}\sum_{v'\in H_u}\bar{\mathbf{z}}_{v'},\qquad \bar{\mathbf{z}}_{v'} = \frac{\mathbf{z}_{v'}}{\|\mathbf{z}_{v'}\|}.
\]
The upstream is initialized from its own-task pretraining (e.g., image-title alignment), which provides both the auxiliary information to be adapted and the reference representation used by the preservation constraints.

\noindent\textbf{Upstream score and fusion head.}
The upstream representations first produce a user–item score $r(u,v)$. A fusion head $F_{\phi}$ combines this score with the downstream logit to produce the final ranking logit $s(u,v)$. In our experiments, we instantiate $F_{\phi}$ with a simple additive form:
\begin{equation}
s(u,v)
= F_{\phi}\bigl(d(u,v), r(u,v)\bigr)
= d(u,v) +
\underbrace{\tau \cos(\mathbf{h}_u,\mathbf{z}_v)}_{r(u,v)},
\label{eq:fusion}
\end{equation}
where $\tau$ is a learned scale. This form gives the upstream a direct interface for correcting the frozen downstream score while recovering the original downstream logit when the upstream contribution is zero. At serving time, the item representations $\mathbf{z}_v$ depend only on item content and can be precomputed and cached, so the upstream adds only history pooling and one cosine per candidate. Throughout training, $d(u,v)$ is treated as a constant, and only the upstream model and fusion parameters are trainable.

\noindent\textbf{Target.}
Given the frozen downstream model $D$, our goal is to learn the upstream model $E$ and fusion head $F_{\phi}$ such that the fused score $s(u,v)$ better ranks the ground-truth next item against competing candidates. This defines the downstream-steering objective.

\subsection{Why Unconstrained Steering Is Insufficient}
\label{sec:method_collapse}

The most direct strategy is \textit{direct fine-tuning}: train the upstream model and fusion head using downstream recommendation supervision alone. Let $\mathcal{B}=\{(u_n,v_n)\}_{n=1}^{B}$ be a minibatch in which $v_n$ is the target item of user $u_n$, and define $s_{n,m}:=s(u_n,v_m)$. We use in-batch sampled-softmax cross-entropy,
\begin{equation}
\mathcal{L}_{\mathrm{rec}}(\mathcal{B})
=-\frac{1}{B}\sum_{n=1}^{B}
\log\frac{\exp(s_{n,n})}
{\sum_{m=1}^{B}\exp(s_{n,m})},
\label{eq:rec}
\end{equation}
where, for each user $u_n$, $v_n$ is the positive target and the remaining target items $\{v_m\}_{m\neq n}$ serve as in-batch negatives. \emph{Direct fine-tuning} minimizes $\mathcal{L}_{\mathrm{rec}}(\mathcal{B})$ with respect to the upstream and fusion parameters while keeping $d(u,v)$ fixed.
Thus, recommendation gradients adapt the upstream toward information that improves the fused ranking beyond the frozen downstream. However, this objective places no constraint on how the upstream representation changes, allowing it to over-specialize to the observed recommendation signal in two ways.
\begin{itemize}[leftmargin=*]

  \item \textbf{Semantic degradation.}
    The upstream is useful because its pretrained representation captures auxiliary information not available to the frozen downstream. However, the recommendation objective does not require $\mathbf{z}_v$ to retain this information. Signals that do not immediately reduce $\mathcal{L}_{\mathrm{rec}}$ can therefore be overwritten during fine-tuning. Excessive semantic degradation can thus discard the very auxiliary information the upstream is meant to contribute, reducing its ability to provide complementary signal to the downstream ranker.

  \item \textbf{Geometric drift.}
    The recommendation objective also places no constraint on how the steered item representations are oriented relative to their pretrained counterparts. This matters because the upstream score $r(u,v)$ in Eq.~\eqref{eq:fusion} is based on cosine similarity. During direct fine-tuning, individual item representations can therefore drift in direction even as $\mathcal{L}_{\mathrm{rec}}$ decreases, altering the cosine structure used to score user--item pairs. Such drift can distort the representation geometry through which the auxiliary signal contributes to recommendation.
\end{itemize}

\begin{figure}[t]
  \centering
  \includegraphics[width=0.85\linewidth]{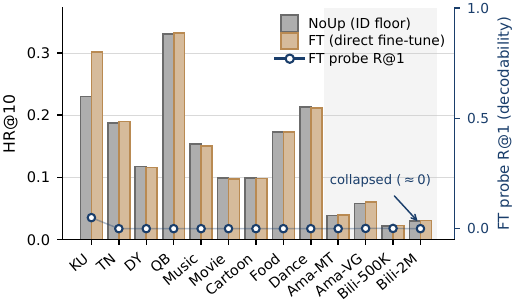}
  \caption{Direct fine-tuning yields inconsistent ranking gains while degrading upstream semantics. Across thirteen datasets with a frozen SASRec downstream and a Swin image upstream, bars compare HR@10 for the downstream-only baseline \texttt{NoUp} and direct fine-tuning \texttt{FT}, while the line reports probe R@1 of the fine-tuned upstream representations. Shading marks the large-tier datasets.}
  \Description{Bar chart over thirteen datasets comparing HR@10 of the downstream-only baseline and direct fine-tuning, with a line showing probe R@1 of the fine-tuned upstream dropping to near zero on all datasets.}
  \label{fig:motivate}
\end{figure}

\noindent\textbf{Empirical observation.}
Figure~\ref{fig:motivate} illustrates this behavior across thirteen datasets using a frozen SASRec downstream~\cite{kang2018self} and a Swin image upstream~\cite{liu2021swin}. The downstream-only baseline, \texttt{NoUp}, ranks with $s(u,v)=d(u,v)$, while direct fine-tuning, \texttt{FT}, optimizes Eq.~\eqref{eq:rec} and ranks with the fused score. The effect of direct fine-tuning on HR@10 varies substantially across datasets, ranging from a clear improvement on KU to negligible or negative changes elsewhere. To measure how much upstream semantic information remains after fine-tuning, we fit a linear probe from the fine-tuned item representation to its title embedding and evaluate held-out top-1 retrieval, denoted probe R@1.
The results help explain the inconsistent recommendation gains: probe R@1 drops to near zero across all datasets, indicating that fine-tuning largely overwrites the pretrained auxiliary information that could complement the frozen ranker. Thus, recommendation-only optimization can substantially reorganize the upstream into a narrow ranker-specific correction rather than reliably extracting complementary signal.

\subsection{Directed Upstream Learning}
\label{sec:dul}

The failure of direct fine-tuning suggests that recommendation supervision provides a useful direction for adaptation, but should not be allowed to arbitrarily reorganize the upstream representation. We therefore propose \textbf{Directed Upstream Learning (DUL)} and formulate upstream adaptation as a constrained optimization problem:
\begin{equation}
\begin{aligned}
\min_{E,F_\phi}\quad
& \mathcal{L}_{\mathrm{rec}}(E,F_\phi;D)\\
\text{s.t.}\quad
& \Delta_{\mathrm{sem}}(E,E_0)\le \epsilon_{\mathrm{sem}},\\
& \Delta_{\mathrm{geo}}(E,E_0)\le \epsilon_{\mathrm{geo}},
\end{aligned}
\label{eq:constrained_dul}
\end{equation}
where $E_0$ is the own-task-pretrained upstream, and
$\Delta_{\mathrm{sem}}$ and $\Delta_{\mathrm{geo}}$ denote semantic and geometric deviation from it. Thus, recommendation performance remains the optimization objective, while the constraints limit over-specialization that would discard the auxiliary information or geometry needed to provide complementary signal. We instantiate these constraints with the semantic and geometric anchors below.

\begin{figure}[t]
  \centering
  \vspace{-0.5cm}
  \includegraphics[width=0.75\linewidth]{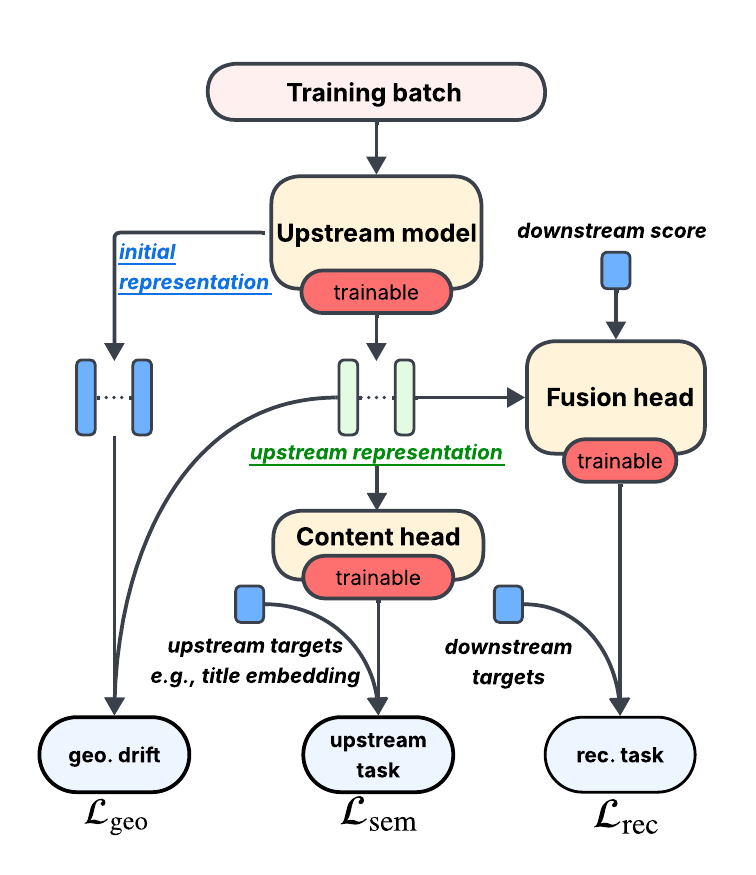}
  \vspace{-0.3cm}
  \caption{Overview of DUL training. Given a training batch, the upstream representations are used to compute the recommendation loss and the semantic and geometric anchor losses.}
  \Description{Diagram of DUL training: upstream representations of a batch feed three paths, the recommendation loss through the fused score with the frozen downstream, the semantic anchor through the content head, and the geometric anchor against cached pretrained representations.}
  \label{fig:method}
\end{figure}

\begin{itemize}[leftmargin=*]

\item\textbf{Semantic anchor.}
To prevent downstream supervision from overwriting the upstream's auxiliary information, DUL retains the upstream own-task objective as a semantic anchor. In the image instance, let $\mathbf{t}_n:=\mathbf{t}_{v_n}$ denote the frozen title embedding of target item $v_n$, and let $\mathbf{z}_n:=\mathbf{z}_{v_n}$ denote its upstream representation. A trainable content head $C_{\psi}$ maps $\mathbf{z}_n$ into the title-embedding space, giving $\mathbf{q}_n=C_{\psi}(\mathbf{z}_n)$. We use one-way image-to-title InfoNCE on the same batch $\mathcal{B}$:
\[
\mathcal{L}_{\mathrm{sem}}(\mathcal{B})
=-\frac{1}{B}\sum_{n=1}^{B}
\log\frac{\exp\!\left(\cos(\mathbf{q}_n,\mathbf{t}_n)/\rho\right)}
{\sum_{m=1}^{B}\exp\!\left(\cos(\mathbf{q}_n,\mathbf{t}_m)/\rho\right)},
\]
where $\rho$ is the InfoNCE temperature. For each target image, its paired title is the positive and the titles of the other target items serve as in-batch negatives. Keeping $\mathcal{L}_{\mathrm{sem}}$ active during directed joint training encourages the representation to remain predictive of the title semantics learned during upstream pretraining while $\mathcal{L}_{\mathrm{rec}}$ steers it toward the frozen downstream. The content head $C_{\psi}$ is used only for the semantic anchor during training and is discarded for recommendation inference.

\item\textbf{Geometric anchor.}
Semantic preservation alone does not constrain the raw representation $\mathbf{z}_v$: the encoder $E$ and content head $C_{\psi}$ can change together while maintaining accurate title retrieval, even if the direction of $\mathbf{z}_v$ drifts. Such drift matters because the upstream scorer in Eq.~\eqref{eq:fusion} directly uses cosine similarity in the raw representation space.
We therefore cache the pretrained item representation $\mathbf{z}_v^0$ after own-task pretraining and penalize directional drift:
\[
\mathcal{L}_{\mathrm{geo}}(\mathcal{B})
=
\frac{1}{B}
\sum_{n=1}^{B}
\left[
1-\cos\!\left(\mathbf{z}_n,\mathbf{z}_n^0\right)
\right].
\]
The cached representation $\mathbf{z}_n^0$ is treated as a constant. By limiting directional drift of each item representation, $\mathcal{L}_{\mathrm{geo}}$ stabilizes the geometry that determines both the pooled user representation and the upstream user--item score.

\end{itemize}

The per-item constraint of the geometric anchor also bounds distortion of the broader representation geometry.

\begin{property}[Geometric stability under bounded directional drift]
\label{prop:geo}
Let $\delta_n = 1-\cos(\mathbf z_n,\mathbf z_n^0)$ denote the
directional drift of item $v_n$. For any two items $v_n,v_m$,
\[
\left|
\cos(\mathbf z_n,\mathbf z_m)
-
\cos(\mathbf z_n^0,\mathbf z_m^0)
\right|
\le
\sqrt{2\delta_n}+\sqrt{2\delta_m}.
\]
Consequently, if $\mathbb E_n[\delta_n]\le\epsilon_{\mathrm{geo}}$, then
\[
\mathbb E_{n,m}\!\left[
\left|
\cos(\mathbf z_n,\mathbf z_m)
-
\cos(\mathbf z_n^0,\mathbf z_m^0)
\right|
\right]
\le
2\sqrt{2\epsilon_{\mathrm{geo}}}.
\]
\end{property}

\noindent\emph{Proof sketch.}
Let $\bar{\mathbf z}$ denote the normalized representation. Since
$\|\bar{\mathbf z}_n-\bar{\mathbf z}_n^0\|=\sqrt{2\delta_n}$,
decomposing the change in pairwise cosine similarity and applying
the triangle and Cauchy--Schwarz inequalities gives the first bound.
Taking expectations and applying Jensen's inequality yields the second.

Property~\ref{prop:geo} shows that bounding individual directional drift also bounds distortion of pairwise cosine similarities. Thus, $\mathcal{L}_{\mathrm{geo}}$ prevents recommendation-driven corrections from arbitrarily reorganizing the pretrained geometry through which the auxiliary signal is expressed. Under additional stability assumptions, this control further bounds changes in the upstream recommendation score, which in turn yields stability guarantees for generalization and cross-consumer reuse (see Appendix~\ref{sec:supp-theory}).

\noindent\textbf{Training objective.}
Given a training batch $\mathcal{B}$, the upstream representations contribute to the recommendation loss through the fused score, to the semantic anchor through the own-task head, and to the geometric anchor through their cached pretrained counterparts. Figure~\ref{fig:method} illustrates these three training paths. In practice, DUL optimizes the soft-penalty objective
\begin{equation}
\mathcal{L}_{\mathrm{DUL}}(\mathcal{B})
=
\mathcal{L}_{\mathrm{rec}}(\mathcal{B})
+
\lambda_{\mathrm{sem}}\mathcal{L}_{\mathrm{sem}}(\mathcal{B})
+
\lambda_{\mathrm{geo}}\mathcal{L}_{\mathrm{geo}}(\mathcal{B}),
\label{eq:objective}
\end{equation}
where $\lambda_{\mathrm{sem}},\lambda_{\mathrm{geo}}\geq 0$ control the strength of the semantic and geometric anchors. The recommendation term drives the upstream toward complementary signal, while the anchors restrict semantic degradation and geometric drift.

\noindent\textbf{Three-phase training.}
Directly starting joint optimization would simultaneously calibrate an untrained fusion head and modify the pretrained upstream representations. DUL instead separates these changes into three phases. First, \textbf{own-task pretraining} trains $E$ and $C_{\psi}$ with $\mathcal{L}_{\mathrm{sem}}$ and caches the resulting item representations $\{\mathbf{z}_v^0\}$. Second, \textbf{fusion catch-up} freezes $E$ and $C_{\psi}$ and trains only $F_{\phi}$ with $\mathcal{L}_{\mathrm{rec}}$, calibrating how the pretrained upstream signal enters the frozen downstream before the representation itself is modified. Third, \textbf{directed joint training} updates $E$, $C_{\psi}$, and $F_{\phi}$ using $\mathcal{L}_{\mathrm{DUL}}$. The downstream model $D$ remains frozen throughout, and $C_{\psi}$ is discarded for recommendation inference.

Importantly, DUL is a training principle rather than an image-specific architecture: another upstream can substitute its own encoder and own-task objective while keeping the frozen downstream, additive interface, and constrained training unchanged.

\section{Experiments}
\label{sec:experiments}

We organize our experiments around four questions.
\textbf{(Q1)} Does DUL reliably improve frozen rankers across downstream architectures and domains?
\textbf{(Q2)} Why does constrained downstream-directed training outperform direct upstream fine-tuning?
\textbf{(Q3)} Does DUL generalize beyond a particular upstream model or modality?
\textbf{(Q4)} Can DUL-trained upstreams be reused across new consumers and composed without retraining their encoders?
We address Q1--Q4 in Sections~\ref{sec:exp-main}--\ref{sec:exp-reuse}, respectively.
\subsection{Experimental setup}
\label{sec:exp-setup}

\noindent\textbf{Datasets and preprocessing.} We evaluate on 13 datasets spanning 2K to 2M users and 1.6K to 144K items. The \emph{small tier} comprises nine micro-video datasets from \textbf{NineRec}~\cite{zhang2024ninerec}: KU, DY, TN, QB, and five Bilibili genres (Movie, Dance, Food, Cartoon, and Music). The \emph{large tier} contains Movies\_and\_TV (Ama\_MT) and Video\_Games (Ama\_VG) from \textbf{Amazon Reviews 2023}~\cite{hou2024bridging}, together with Bili\_500K and Bili\_2M from NineRec.
All datasets provide chronological user interactions together with item images and titles.
For each user, we reserve the last interaction for testing, the preceding one for validation, and use the remaining interactions for training.
We evaluate next-item prediction by ranking the held-out target against the full item catalog.

\noindent\textbf{Tasks and metrics.}
Our main upstream is an image encoder pretrained to align each item image with its title. The downstream is an ID-only sequential recommender that takes the user’s item-ID history and a candidate item ID as input.
To evaluate the recommendation performance, we report HR@10 (Hit Ratio @10) as the main metric and NDCG@10 (Normalized Discounted Cumulative Gain) as a secondary ranking metric, with full NDCG@10 results in Appendix~\ref{app:ndcg}.
To diagnose upstream information collapse, we freeze the resulting item representations and fit a ridge-regression map to the fixed title-embedding space on a random 80\% of items.
We then evaluate top-1 title retrieval on the remaining 20\%, using their titles as candidates, reported as probe R@1.
A high probe R@1 indicates that pretrained title information remains linearly decodable after downstream-directed training.

\noindent\textbf{Methods compared.}
We compare three main settings.
\ding{182} NoUp (no upstream) uses the frozen downstream alone.
\ding{183} FT (direct fine-tuning) attaches the pretrained upstream through the same fusion interface as DUL and updates the upstream and fusion head using only the recommendation loss.
\ding{184} DUL (Directed Upstream Learning) starts from the same pretrained upstream but constrains downstream-directed training with the semantic and geometric anchors.
Thus, FT and DUL receive the same recommendation supervision and differ only in whether upstream adaptation is constrained. We introduce a frozen-upstream baseline and additional constrained-adaptation baselines in Section~\ref{sec:exp-ablation} to isolate the effects of downstream steering and the proposed constraints.

\begin{table*}[t]
\centering
\caption{Main results with the image upstream across four frozen downstream architectures. Values are mean HR@10 (\%), with held-out probe R@1 in parentheses. \texttt{NoUp} is the ID-only downstream, \texttt{FT} is direct fine-tuning, and \texttt{DUL} is our method. The best HR@10 for each backbone is in \textbf{bold}. Large-tier standard deviations round to 0.0 at the reported precision and are omitted. }
\label{tab:main}
\resizebox{\textwidth}{!}{
\begin{tabular}{l ccc ccc ccc ccc}
\toprule
& \multicolumn{3}{c}{SASRec} & \multicolumn{3}{c}{BERT4Rec} & \multicolumn{3}{c}{NextItNet} & \multicolumn{3}{c}{GRU4Rec} \\
\cmidrule(lr){2-4} \cmidrule(lr){5-7} \cmidrule(lr){8-10} \cmidrule(lr){11-13}
Dataset & \texttt{NoUp} & \texttt{FT} & \texttt{DUL} & \texttt{NoUp} & \texttt{FT} & \texttt{DUL} & \texttt{NoUp} & \texttt{FT} & \texttt{DUL} & \texttt{NoUp} & \texttt{FT} & \texttt{DUL} \\
\midrule
KU      & 23.0 & 30.2\textsubscript{$\pm .2$}\,(.05) & \textbf{30.7}\textsubscript{$\pm .2$}\,(.98) & 20.5 & 25.0\textsubscript{$\pm .2$}\,(.10) & \textbf{26.4}\textsubscript{$\pm .2$}\,(.99) & 20.6 & 24.6\textsubscript{$\pm .5$}\,(.21) & \textbf{24.9}\textsubscript{$\pm .2$}\,(.99) & 20.6 & 24.0\textsubscript{$\pm .2$}\,(.58) & \textbf{25.6}\textsubscript{$\pm .2$}\,(.98) \\
TN      & 18.8 & 19.0\textsubscript{$\pm .2$}\,(.00) & \textbf{23.3}\textsubscript{$\pm .3$}\,(.96) & 10.6 & 18.3\textsubscript{$\pm .4$}\,(.00) & \textbf{20.4}\textsubscript{$\pm .2$}\,(.94) & 12.7 & 18.6\textsubscript{$\pm .3$}\,(.00) & \textbf{18.7}\textsubscript{$\pm .1$}\,(.93) & 6.0  & 21.4\textsubscript{$\pm .5$}\,(.00) & \textbf{22.9}\textsubscript{$\pm .1$}\,(.90) \\
DY      & 11.8 & 11.6\textsubscript{$\pm .1$}\,(.00) & \textbf{13.4}\textsubscript{$\pm .1$}\,(.98) & 5.3  & \textbf{12.3}\textsubscript{$\pm .2$}\,(.00) & 12.0\textsubscript{$\pm .2$}\,(.97) & 6.4  & \textbf{11.6}\textsubscript{$\pm .1$}\,(.00) & 11.0\textsubscript{$\pm .1$}\,(.98) & 2.6  & \textbf{12.4}\textsubscript{$\pm .2$}\,(.00) & 12.3\textsubscript{$\pm .1$}\,(.99) \\
QB      & 33.1 & 33.2\textsubscript{$\pm .1$}\,(.00) & \textbf{35.9}\textsubscript{$\pm .1$}\,(.95) & 15.4 & 31.3\textsubscript{$\pm .4$}\,(.19) & \textbf{33.5}\textsubscript{$\pm .3$}\,(.95) & 21.1 & 29.6\textsubscript{$\pm .7$}\,(.14) & \textbf{31.5}\textsubscript{$\pm .1$}\,(.93) & 3.4  & 32.6\textsubscript{$\pm .2$}\,(.04) & \textbf{34.1}\textsubscript{$\pm .2$}\,(.93) \\
Music   & 15.4 & 15.1\textsubscript{$\pm .0$}\,(.00) & \textbf{16.9}\textsubscript{$\pm .1$}\,(.99) & 13.0 & 16.0\textsubscript{$\pm .1$}\,(.01) & \textbf{17.1}\textsubscript{$\pm .1$}\,(.99) & 11.0 & 14.4\textsubscript{$\pm .3$}\,(.00) & \textbf{14.6}\textsubscript{$\pm .1$}\,(.99) & 10.8 & 15.2\textsubscript{$\pm .1$}\,(.11) & \textbf{16.7}\textsubscript{$\pm .1$}\,(.99) \\
Movie   & 9.9  & 9.8\textsubscript{$\pm .0$}\,(.00)  & \textbf{10.9}\textsubscript{$\pm .1$}\,(.99) & 7.0  & 9.5\textsubscript{$\pm .1$}\,(.01)  & \textbf{10.0}\textsubscript{$\pm .1$}\,(.99) & 6.1  & 7.7\textsubscript{$\pm .5$}\,(.00)  & \textbf{8.1}\textsubscript{$\pm .1$}\,(.99)  & 5.6  & 9.3\textsubscript{$\pm .2$}\,(.03)  & \textbf{9.7}\textsubscript{$\pm .2$}\,(.99) \\
Cartoon & 10.0 & 9.9\textsubscript{$\pm .0$}\,(.00)  & \textbf{10.6}\textsubscript{$\pm .3$}\,(1.00) & 7.5  & 10.3\textsubscript{$\pm .2$}\,(.05) & \textbf{10.5}\textsubscript{$\pm .1$}\,(.99) & 7.2  & 8.7\textsubscript{$\pm .2$}\,(.00)  & \textbf{9.2}\textsubscript{$\pm .1$}\,(.99)  & 6.2  & \textbf{10.1}\textsubscript{$\pm .1$}\,(.18) & 9.8\textsubscript{$\pm .1$}\,(.99) \\
Food    & 17.4 & 17.3\textsubscript{$\pm .1$}\,(.00) & \textbf{18.1}\textsubscript{$\pm .3$}\,(.72) & 10.8 & 13.0\textsubscript{$\pm 1.2$}\,(.00) & \textbf{16.7}\textsubscript{$\pm .2$}\,(.88) & 9.0  & 10.3\textsubscript{$\pm 1.1$}\,(.00) & \textbf{13.2}\textsubscript{$\pm .2$}\,(.91) & 2.9  & 10.7\textsubscript{$\pm .2$}\,(.00) & \textbf{11.4}\textsubscript{$\pm .3$}\,(.86) \\
Dance   & 21.4 & 21.2\textsubscript{$\pm .0$}\,(.00) & \textbf{21.5}\textsubscript{$\pm .2$}\,(.89) & 15.8 & 18.5\textsubscript{$\pm .5$}\,(.00) & \textbf{19.4}\textsubscript{$\pm .2$}\,(.89) & 15.3 & 15.2\textsubscript{$\pm .2$}\,(.01) & \textbf{18.2}\textsubscript{$\pm .1$}\,(.94) & 12.4 & 17.7\textsubscript{$\pm .5$}\,(.00) & \textbf{18.8}\textsubscript{$\pm .2$}\,(.86) \\
\midrule
Ama\_MT      & 3.9 & 4.0\,(.00) & \textbf{5.6}\,(.70) & 2.3 & 3.8\,(.01) & \textbf{4.6}\,(.66) & 1.7 & 4.2\,(.02) & \textbf{4.6}\,(.63) & 2.1 & 4.5\,(.02) & \textbf{4.9}\,(.65) \\
Ama\_VG   & 5.8 & 6.0\,(.00) & \textbf{7.2}\,(.82) & 5.2 & 6.6\,(.00) & \textbf{6.8}\,(.78) & 4.4 & \textbf{6.7}\,(.04) & 6.6\,(.75) & 5.0 & \textbf{7.3}\,(.02) & 7.1\,(.78) \\
Bili\_500K     & 2.2 & 2.3\,(.00) & \textbf{2.6}\,(.58) & 1.3 & 2.1\,(.00) & \textbf{2.1}\,(.57) & 1.2 & 1.5\,(.00) & \textbf{1.9}\,(.57) & 0.9 & 2.1\,(.00) & \textbf{2.2}\,(.58) \\
Bili\_2M       & 3.0 & 3.1\,(.00) & \textbf{3.3}\,(.82) & 2.2 & 2.5\,(.00) & \textbf{2.8}\,(.82) & 2.3 & 2.5\,(.00) & \textbf{2.6}\,(.83) & 2.0 & 2.3\,(.00) & \textbf{2.6}\,(.82) \\
\bottomrule
\end{tabular}
}
\end{table*}

\noindent\textbf{Implementation details.}
Unless otherwise stated, we initialize the image upstream from a pretrained Swin-B~\cite{liu2021swin} and project its output to a 64-dimensional representation; a frozen MiniLM~\cite{wang2020minilm} encoder provides the title embeddings for the semantic objective.
Following the three-phase training procedure in Section~\ref{sec:dul}, own-task pretraining and fusion catch-up each run for 10 epochs, followed by up to 30 epochs of directed joint training.
For each dataset, the same own-task-pretrained upstream checkpoint is reused across downstream architectures and training seeds, so FT and DUL always start from the same upstream representation.
We optimize with Adam using learning rates of $3\times10^{-5}$ for the image encoder and $10^{-3}$ for the content and fusion heads, with a batch size of 512 and user histories truncated to the 50 most recent items.
We set $\lambda_{\mathrm{sem}}=1$ and select $\lambda_{\mathrm{geo}}\in\{0.1,0.5,1\}$ according to validation HR@10.
Results are averaged over five seeds for the nine small-tier datasets and three seeds for the four large-tier datasets.
All experiments use NVIDIA H200 GPUs; Bili\_500K and Bili\_2M use four-GPU data parallelism, while the remaining datasets use a single GPU.

\subsection{Reliable Improvement Across Frozen Rankers}
\label{sec:exp-main}

Table~\ref{tab:main} reports the main results across four frozen downstream architectures and 13 datasets.
The downstreams cover attention-based recommenders, SASRec~\cite{kang2018self} and BERT4Rec~\cite{sun2019bert4rec}, the convolutional NextItNet~\cite{yuan2019simple}, and the recurrent GRU4Rec~\cite{hidasi2016session}.
We compare the downstream-only baseline (NoUp), direct fine-tuning (FT), and DUL in terms of recommendation performance (HR@10) and diagnose the upstream representation (probe R@1).

\noindent\textbf{DUL consistently improves the frozen downstream.}
Across all four downstream architectures, DUL improves over NoUp on every dataset, yielding gains in all 52 architecture--dataset settings.
It also outperforms FT in 45 of 52 settings, with one additional tie: 13/13 wins for SASRec, 11/13 for both BERT4Rec and NextItNet, and 10/13 for GRU4Rec. NDCG@10 shows the same overall pattern, with DUL outperforming NoUp in 52/52 settings and FT in 46/52 settings (full results are provided in Appendix~\ref{app:ndcg}).
This consistent improvement across attention-, convolution-, and recurrent-based recommenders shows that DUL can reliably extract upstream signal that complements the frozen ranker.

\noindent\textbf{DUL preserves upstream decodability while FT largely destroys it.}
Across all 52 settings, DUL maintains high probe R@1, ranging from 0.57 to 1.00, while FT yields probe R@1 at or below 0.05 in 45 settings, indicating that title information is no longer linearly recoverable from the fine-tuned representation in most cases.
This result supports the diagnosis in Section~\ref{sec:method_collapse}: recommendation-only training can overwrite broad pretrained auxiliary information, degrading its ability to reliably complement the frozen ranker. In contrast, DUL retains this information while directing the upstream toward the downstream objective, yielding more consistent recommendation improvements.

This pattern also extends beyond the four classical backbones: on a frozen HSTU generative recommender~\cite{zhai2024hstu}, DUL outperforms both NoUp and FT on all 13 domains in HR@10 and NDCG@10 (see Appendix~\ref{sec:exp-hstu}).

\subsection{Why Does Constrained Upstream Training Improve Frozen-Ranker Performance?}
\label{sec:exp-ablation}

A natural question is whether DUL benefits simply from constraining adaptation, rather than from its specific semantic and geometric anchors.
We therefore compare against three established strategies that constrain
different aspects of adaptation.
L2-SP~\cite{li2018l2sp} penalizes deviation of the encoder parameters from the own-task-pretrained checkpoint, using a regularization weight selected from $\{10^{-3}, 10^{-2}, 10^{-1}\}$.
LwF~\cite{li2016lwf} preserves the pretrained own-task behavior by matching the current content-head output to its frozen pretrained output with an MSE loss, weighted by a factor selected from $\{0.5, 1.0, 2.0\}$.
LoRA~\cite{hu2022lora} instead restricts adaptation capacity by inserting low-rank adapters into the query and value projections while keeping the pretrained projections frozen, with rank selected from $\{4, 8, 16\}$ and the scaling factor set to twice the rank.
For each method, we select its hyperparameter per dataset using validation HR@10, matching the selection budget used for DUL's geometric anchor.
FT provides the unconstrained reference, fully updating the encoder and fusion head with $\mathcal{L}_{\mathrm{rec}}$ alone.

All methods start from the same own-task-pretrained upstream, use the same frozen SASRec downstream and additive fusion interface, and retain the same recommendation objective and training schedule.
During phase 3, only the adaptation constraint differs across methods.
This isolates whether DUL's gains arise merely from limiting upstream changes or specifically from preserving its semantic capability and representation geometry.

\noindent\textbf{DUL outperforms generic adaptation constraints.}
As shown in Table~\ref{tab:adaptation_baselines}, DUL achieves the best HR@10 on 12 of 13 datasets, with LwF leading only on Food by 0.1 point.
Although LwF improves over direct fine-tuning on several smaller datasets, its gains do not consistently transfer to the larger datasets. L2-SP and LoRA provide even less improvement over FT.
These results suggest that conventional adaptation constraints, which primarily limit how the pretrained model changes, do not transfer directly to our frozen-consumer setting: preserving parameters, outputs, or adaptation capacity alone does not reliably expose auxiliary information that complements a particular frozen ranker. DUL instead couples downstream-directed steering with explicit preservation of the upstream's semantic capability and representation geometry.
We next isolate the contribution of each anchor through ablation.

\begin{table}[h]
  \centering
  \caption{Alternative adaptation strategies with a frozen SASRec downstream.
HR@10 (\%); small-tier values for \texttt{L2-SP}, \texttt{LwF}, and \texttt{LoRA} are mean\textsubscript{$\pm$std} over five seeds with the per-dataset hyperparameter selected on validation HR@10 (\texttt{NoUp}/\texttt{FT}/\texttt{DUL} standard deviations appear in Table~\ref{tab:main}); best per dataset is in bold.}
  \label{tab:adaptation_baselines}
  \begin{tabular}{lcccccc}
    \toprule
    Dataset & \texttt{NoUp} & \texttt{FT} & \texttt{L2-SP} & \texttt{LwF} & \texttt{LoRA} & \texttt{DUL} \\
    \midrule
    KU      & 23.0 & 30.2 & 30.2\textsubscript{$\pm .2$} & 30.5\textsubscript{$\pm .2$} & 29.7\textsubscript{$\pm .7$} & \textbf{30.7} \\
    TN      & 18.8 & 19.0 & 18.9\textsubscript{$\pm .1$} & 21.6\textsubscript{$\pm .3$} & 18.7\textsubscript{$\pm .1$} & \textbf{23.3} \\
    DY      & 11.8 & 11.6 & 11.8\textsubscript{$\pm .1$} & 13.2\textsubscript{$\pm .1$} & 11.7\textsubscript{$\pm .0$} & \textbf{13.4} \\
    QB      & 33.1 & 33.2 & 33.4\textsubscript{$\pm .1$} & 35.6\textsubscript{$\pm .1$} & 33.2\textsubscript{$\pm .1$} & \textbf{35.9} \\
    Music   & 15.4 & 15.1 & 15.2\textsubscript{$\pm .1$} & 15.3\textsubscript{$\pm .0$} & 15.3\textsubscript{$\pm .0$} & \textbf{16.9} \\
    Movie   &  9.9 &  9.8 &  9.8\textsubscript{$\pm .1$} & 10.0\textsubscript{$\pm .1$} &  9.8\textsubscript{$\pm .1$} & \textbf{10.9} \\
    Cartoon & 10.0 &  9.9 &  9.9\textsubscript{$\pm .0$} &  9.9\textsubscript{$\pm .0$} &  9.9\textsubscript{$\pm .0$} & \textbf{10.6} \\
    Food    & 17.4 & 17.3 & 17.2\textsubscript{$\pm .1$} & \textbf{18.2}\textsubscript{$\pm .1$} & 17.2\textsubscript{$\pm .0$} & 18.1 \\
    Dance   & 21.4 & 21.2 & 21.2\textsubscript{$\pm .0$} & 21.1\textsubscript{$\pm .1$} & 21.2\textsubscript{$\pm .0$} & \textbf{21.5} \\
    \midrule
    Ama\_MT    & 3.9 & 4.0 & 3.8 & 3.8 & 3.6 & \textbf{5.6} \\
    Ama\_VG    & 5.8 & 6.0 & 6.0 & 5.6 & 4.9 & \textbf{7.2} \\
    Bili\_500K & 2.2 & 2.3 & 2.2 & 2.3 & 2.1 & \textbf{2.6} \\
    Bili\_2M   & 3.0 & 3.1 & 3.0 & 3.1 & 3.0 & \textbf{3.3} \\
    \bottomrule
  \end{tabular}%
\end{table}

\begin{table}[t]
  \centering
  \caption{
    Component ablation with a frozen SASRec downstream.
    Values are mean HR@10 (\%), with probe R@1 in parentheses.
    \texttt{Frozen} keeps the own-task-pretrained upstream fixed and trains only the fusion head.
    \texttt{FT} uses recommendation loss alone; $+\mathcal{L}_{\mathrm{sem}}$ and $+\mathcal{L}_{\mathrm{geo}}$ add only the indicated anchor to \texttt{FT}, while \texttt{DUL} uses both.
    }
  \label{tab:ablation}
  \resizebox{\columnwidth}{!}{
  \begin{tabular}{lccccc}
    \toprule
    Dataset & \texttt{Frozen} & \texttt{FT} & $+\mathcal{L}_{\mathrm{sem}}$ & $+\mathcal{L}_{\mathrm{geo}}$ & \texttt{DUL} \\
    \midrule
    KU & 25.9 & 30.2\,(.05) & 30.4\,(.99) & 30.6\,(.48) & \textbf{30.7}\,(.98) \\
    TN & 19.2 & 19.0\,(.00) & 21.9\,(.99) & 22.8\,(.70) & \textbf{23.3}\,(.96) \\
    DY & 11.3 & 11.6\,(.00) & 13.3\,(1.00) & 13.4\,(.78) & \textbf{13.4}\,(.98) \\
    QB & 35.2 & 33.2\,(.00) & 34.9\,(.97) & 35.1\,(.88) & \textbf{35.9}\,(.95) \\
    Music & 16.6 & 15.1\,(.00) & 15.3\,(1.00) & 16.8\,(.97) & \textbf{16.9}\,(.99) \\
    Movie & 9.3 & 9.8\,(.00) & 10.2\,(1.00) & 10.7\,(.64) & \textbf{10.9}\,(.99) \\
    Cartoon & 10.4 & 9.9\,(.00) & 9.9\,(1.00) & 10.4\,(.91) & \textbf{10.6}\,(1.00) \\
    Food & 16.2 & 17.3\,(.00) & 18.1\,(.90) & 17.8\,(.08) & \textbf{18.1}\,(.72) \\
    Dance & 19.8 & 21.2\,(.00) & 21.1\,(.95) & 21.3\,(.14) & \textbf{21.5}\,(.89) \\
    \midrule
    Ama\_MT & 5.0 & 4.0\,(.00) & 5.2\,(.70) & 5.3\,(.20) & \textbf{5.6}\,(.70) \\
    Ama\_VG & 6.2 & 6.0\,(.00) & 6.1\,(.79) & 6.8\,(.23) & \textbf{7.2}\,(.82) \\
    Bili\_500K & 2.4 & 2.3\,(.00) & 2.2\,(.54) & 2.4\,(.08) & \textbf{2.6}\,(.58) \\
    Bili\_2M & 2.8 & 3.1\,(.00) & 3.1\,(.73) & 3.2\,(.05) & \textbf{3.3}\,(.83) \\
    \bottomrule
  \end{tabular}
  }
\end{table}

\noindent\textbf{Both downstream direction and constraints matter.}
Compared with NoUp in Table~\ref{tab:main}, Frozen improves HR@10 on 8 of 13 datasets but degrades it on 5. Thus, the pretrained upstream provides additional content information beyond the ID-only downstream, but without downstream-directed steering, this information is not consistently useful to the frozen ranker.
DUL instead improves over Frozen on all 13 datasets, indicating that the upstream should be directed by downstream supervision, but within an appropriately constrained adaptation space. We further evaluate variants of the frozen-upstream baseline with alternative recommendation adapters and observe consistent results (see Appendix~\ref{app:frozen-adapter}).

\noindent\textbf{The two anchors play complementary roles.}
The semantic and geometric anchors have different emphases but contribute jointly to recommendation performance. Relative to FT, the geometric anchor improves HR@10 on all 13 datasets, while the semantic anchor restores much of the pretrained semantic information. More importantly, their effects are complementary: adding $\mathcal{L}_{\mathrm{geo}}$ on top of $\mathcal{L}_{\mathrm{sem}}$ improves HR@10 on 12 of 13 datasets with one tie, and adding $\mathcal{L}_{\mathrm{sem}}$ on top of $\mathcal{L}_{\mathrm{geo}}$ yields the same 12/13 improvement pattern. Additionally, the semantic anchor greatly raises probe R@1, confirming its stronger role in retaining broad auxiliary information and providing a basis for the reusability results in Section~\ref{sec:exp-reuse}.

\subsection{Generality Across Upstreams}
\label{sec: general}

\begin{figure}[t]
    \centering
    \includegraphics[width=0.8\linewidth]{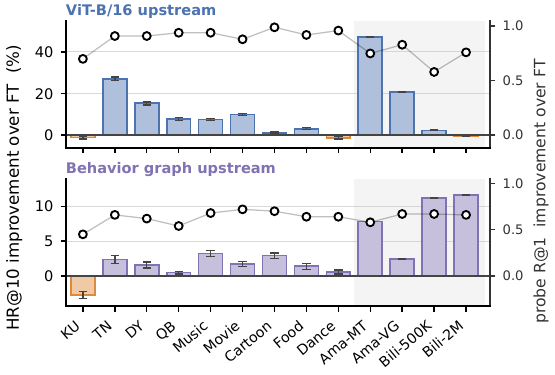}
    \caption{Generality across upstreams with a frozen SASRec downstream.
    The top panel uses a ViT-B/16 image upstream, and the bottom uses a behavior-graph upstream. Error bars denote standard deviation across runs.
    Bars show the relative HR@10 improvement of DUL over FT, while lines show the corresponding increase in probe R@1. The image probe measures title retrieval, whereas the graph probe measures agreement with interaction-derived user neighborhoods. Shading marks the large-tier datasets.}
    \Description{Two panels of bars and lines over thirteen datasets: relative HR@10 improvement of DUL over direct fine-tuning and the increase in probe R@1, for a ViT-B/16 image upstream (top) and a behavior-graph upstream (bottom).}
    \label{fig:generality}
\end{figure}

The main experiments use a Swin image upstream.
We next fix the downstream to SASRec and vary the upstream model and auxiliary source to test whether DUL depends on this particular instantiation.

\noindent\textbf{Alternative image encoder.}
We replace Swin with ViT-B/16~\cite{dosovitskiy2020vit} while keeping the downstream and training protocol unchanged.
As shown in Figure~\ref{fig:generality}, DUL outperforms FT on 10 of 13 datasets while consistently retaining substantially more title information.
Thus, the benefit of constrained downstream-directed training is not specific to the Swin encoder.

\noindent\textbf{Behavior-graph upstream.}
To move beyond image content, we construct an upstream from user--item interactions.
Using training interactions only, we form a user--item matrix $R$ and define a user--user contrastive own task: for each user, the positive is the most similar other user according to cosine similarity between their interaction vectors in $R$, while other users in the batch serve as negatives.
We instantiate the behavior upstream with LightGCN~\cite{he2020lightgcn} on the user--item graph, initialized from a truncated SVD of the interaction matrix. Its user and item representations replace the image representations in the same cosine-based fusion interface. During DUL training, recommendation supervision steers these representations toward the frozen SASRec downstream, while the user--user contrastive own task anchors the interaction structure.
We adapt the preservation probe accordingly: probe R@1 measures whether each user's nearest neighbor in the learned representation space matches its interaction-derived top-1 neighbor.

As shown in Figure~\ref{fig:generality}, DUL outperforms FT on 12 of 13 datasets and maintains probe R@1 of 0.57--0.77, compared with 0.04--0.13 for FT.
These results suggest that \textit{the same mechanism persists}: although the auxiliary source, encoder, own task, and preservation target all differ from the image setting, constraining upstream adaptation helps prevent the model from overwriting auxiliary information learned from its own task and yields more reliable recommendation gains.
We next examine whether the resulting upstream remains useful beyond the directing ranker.

\subsection{Reusability Beyond the Directing Downstream}
\label{sec:exp-reuse}
The preceding results suggest that DUL avoids collapsing the upstream into a narrow correction for the directing downstream. We next examine a broader consequence of this behavior: whether the resulting representation retains information beyond the training target, remains useful to new frozen downstreams, and can be composed with independently trained upstreams.

\noindent\textbf{DUL preserves information beyond its own-task target.}
We evaluate whether the steered representation retains information beyond that captured by the standard title probe (Title R@1), using the two Amazon datasets in Table~\ref{tab:reuse-probe}.
We first evaluate title retrieval in an alternative MPNet~\cite{song2020mpnet} embedding space that is never used during DUL training.
Specifically, we freeze the resulting item representations, learn a linear mapping to MPNet title embeddings, and report top-1 retrieval as MPNet R@1.
We then examine content attributes that are also unseen during training.
Attr.\ F1 measures how well a linear classifier can recover genre for movies (19 classes) or platform for video games (7 classes), while NN Purity@10 measures the fraction of an item's ten nearest neighbors that share the same attribute, directly probing local structure.

Frozen provides the downstream-agnostic pretrained reference since its upstream representation is never specialized toward any downstream recommendation task.
As shown in Table~\ref{tab:reuse-probe}, FT loses a large fraction of this information across all three additional measures.
In contrast, DUL retains substantially more of the original information and remains consistently much closer to Frozen than FT.
Thus, the information retained by DUL extends beyond the specific semantic target used by its anchor, indicating that constrained adaptation preserves broader auxiliary structure rather than merely optimizing the title probe.

\begin{table}[t]
  \centering
  \caption{
    Preservation of upstream information beyond the standard own-task probe (Title R@1).
    MPNet R@1 evaluates title retrieval in an alternative text embedding space;
    Attr. F1 predicts genre on Ama\_MT and platform on Ama\_VG;
    NN Purity@10 measures the fraction of the ten nearest neighbors sharing the corresponding attribute.
    }
  \label{tab:reuse-probe}
  \resizebox{\columnwidth}{!}{
  \begin{tabular}{llcccc}
    \toprule
    Dataset & Method & Title R@1 & MPNet R@1 & Attr. F1 & NN Purity@10 \\
    \midrule
    Ama\_MT & \texttt{Frozen}  & 0.71 & 0.26 & 0.35 & 0.48 \\
           & \texttt{FT}      & 0.00 & 0.00 & 0.23 & 0.24 \\
           & \texttt{DUL}     & 0.68 & 0.23 & 0.32 & 0.43 \\
    \midrule
    Ama\_VG     & \texttt{Frozen}  & 0.85 & 0.42 & 0.57 & 0.80 \\
           & \texttt{FT}      & 0.04 & 0.02 & 0.44 & 0.58 \\
           & \texttt{DUL}     & 0.69 & 0.28 & 0.57 & 0.72 \\
    \bottomrule
  \end{tabular}}
\end{table}

\noindent\textbf{DUL remains reusable by other downstreams.}
We next test whether an upstream steered toward one downstream can be reused by another \textit{without further encoder training}.
We use SASRec as the directing downstream and first train the upstream with either FT or DUL.
We then freeze this trained upstream and pair it with a different pretrained, frozen downstream $B$ among GRU4Rec, NextItNet, and BERT4Rec.
For each new downstream, neither the upstream encoder nor downstream $B$ is updated, and we train only a fresh fusion head to calibrate the reused upstream score.

Table~\ref{tab:reuse-cross} compares four settings.
\textit{Generic} uses the own task pretrained upstream before any downstream-directed training and therefore serves as a downstream-agnostic reuse reference.
\textit{Reuse-FT} and \textit{Reuse-DUL} reuse the upstream previously trained against SASRec with FT or DUL, respectively.
\textit{Retrain} instead trains DUL directly with downstream $B$ and serves as the upper bound reference.
We report the mean HR@10 gain over downstream $B$ alone across the 13 datasets.

The upstream produced by FT transfers poorly, improving the new downstream by only +0.3 points on average.
In contrast, Reuse-DUL yields a +3.0-point average gain and outperforms Reuse-FT in 38 of 39 dataset--downstream settings.
Reuse-DUL also exceeds the Generic upstream by +3.0 versus +1.7 points on average and in 31 of 39 settings, showing that DUL can steer the upstream toward information useful to SASRec while retaining, and even improving, its utility to other downstreams. In contrast, the gains learned by FT are largely specific to the directing downstream and transfer poorly to new consumers.
The gap between retraining DUL and reusing DUL quantifies the cost of zero-shot encoder reuse.
Overall, a DUL-steered upstream can transfer across frozen downstreams by retraining only the lightweight fusion head.

\begin{table}[t]
  \centering
  \small
  \caption{Cross-downstream reuse of an upstream steered toward SASRec. Values are mean HR@10 gains over the ID-only downstream $B$ across 13 datasets. Generic uses the own-task-pretrained upstream without downstream-directed training; Reuse-FT and Reuse-DUL freeze the upstream previously steered toward SASRec and train only a new fusion head for $B$; Retrain applies DUL directly to $B$. The last column counts datasets where Reuse-DUL outperforms Reuse-FT.}
  \label{tab:reuse-cross}
  \resizebox{\columnwidth}{!}{
  \begin{tabular}{lccccc}
    \toprule
    Downstream $B$ & Generic & Reuse-FT  & Reuse-DUL & Retrain & DUL$>$FT \\
    \midrule
    GRU4Rec   & +2.2 & +0.3  & +3.6 & +7.5 & 12/13 \\
    NextItNet & +1.4 & +0.3  & +2.4 & +3.5 & 13/13 \\
    BERT4Rec  & +1.4 & +0.3  & +3.0 & +5.1 & 13/13 \\
    \midrule
    All (39)  & +1.7 & +0.3  & +3.0 & +5.4 & 38/39 \\
    \bottomrule
  \end{tabular}}
\end{table}

\begin{figure}[t]
    \centering
    \includegraphics[width=0.8\linewidth]{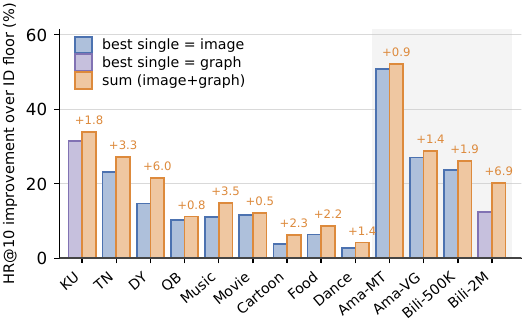}
    \caption{Composition of the image and graph DUL upstreams. Bars show relative HR@10 improvement over the ID-only downstream for the stronger single upstream and their calibrated additive composition. Labels report the composition's relative gain over the stronger single upstream.}
    \Description{Bar chart over thirteen datasets comparing relative HR@10 improvement over the ID-only downstream for the stronger single upstream and the additive composition of the image and graph DUL upstreams; the composition is higher on every dataset.}
    \label{fig:compose}
\end{figure}

\noindent\textbf{Independently trained DUL upstreams are composable.}
We finally ask whether reusable upstreams carrying different auxiliary signals can be combined without joint retraining.
We independently train the image and behavior-graph upstreams with DUL against the same frozen SASRec downstream. After DUL training, both encoders are frozen, and we combine their auxiliary scores as
\[
s_{\mathrm{comp}}(u,v)
=
d(u,v)
+
\alpha r_{\mathrm{graph}}(u,v)
+
\gamma r_{\mathrm{image}}(u,v),
\]
where only the two scalar weights $\alpha$ and $\gamma$ are selected on validation data, and both upstreams remain frozen during composition.
Figure~\ref{fig:compose} compares this composition with the stronger of the two individual upstreams on each dataset.
The stronger upstream varies across datasets, confirming that the two auxiliary sources capture different information.
Yet their composition improves over the stronger single upstream on all 13 datasets, with relative gains of 0.5\%--6.9\%.
This highlights a practical benefit of DUL: by avoiding ranker-specific collapse, independently trained upstreams retain distinct auxiliary signals that can later be reused and combined through the shared additive interface without joint encoder training.

\section{Limitations}
Our study of upstream adaptation for frozen rankers has several limitations. Although our evaluation spans diverse experimental settings, most controlled experiments use image-based upstreams and sequential recommendation benchmarks. Extending DUL to language or multimodal upstreams remains future work. We also deliberately use a simple cosine-based additive interface to isolate upstream adaptation; more expressive interfaces may change the interaction between adaptation and preservation. Finally, DUL assumes a meaningful pretrained own task that provides useful auxiliary structure. When this prior is weak or poorly aligned with recommendation, strong anchoring may unnecessarily restrict adaptation. We also do not quantify the training cost of upstream adaptation relative to retraining the downstream.

\section{Conclusion}
We studied how to reliably improve a frozen recommender by making independently trained upstream signals more complementary to it.
Direct recommendation fine-tuning provides ranker-aware supervision but can over-specialize the upstream, leading to inconsistent gains and severe representation collapse.
We introduced Directed Upstream Learning (DUL), which combines recommendation steering with semantic and geometric anchors that constrain upstream adaptation and preserve useful own-task information and pretrained geometry.
The same mechanism extends to alternative image and behavior-graph upstreams, and the resulting representations preserve broader auxiliary information, transfer to other frozen downstreams, and support additive composition.
Together, these results show that constraining upstream adaptation keeps the upstream from collapsing into a ranker-specific correction and yields more reliable gains.

\clearpage

\section*{Ethics and Privacy Statement}
Our work studies how to steer pretrained upstream representations toward the needs of a fixed downstream recommender. While the proposed method does not introduce new forms of user data collection, its deployment in real-world recommendation systems may inherit existing concerns regarding privacy, fairness, and exposure bias from the underlying behavioral data and downstream model. In particular, downstream-directed training could reinforce biases already present in the frozen consumer if its feedback is treated as the sole optimization signal. Our semantic and geometric constraints partially limit such over-specialization by preserving structure learned independently of the downstream model, but they do not eliminate these broader risks. In practice, deployment should therefore be accompanied by appropriate privacy safeguards, bias and subgroup evaluations, and monitoring of downstream recommendation outcomes.

\bibliographystyle{ACM-Reference-Format}
\bibliography{references_verified_updated}

\appendix
\onecolumn

\section{NDCG@10 Results}
\label{app:ndcg}

Table~\ref{tab:main-ndcg} reports NDCG@10 as a ranking-quality companion to the HR@10 results in Table~\ref{tab:main}, using the identical runs, methods, and frozen downstream architectures. The held-out probe R@1 is a property of the representation and is metric-independent, so it is reported once in Table~\ref{tab:main}. Consistent with the HR@10 results, DUL attains the best NDCG@10 in 46 of 52 architecture--dataset settings; the few exceptions coincide with the soft spots observed under HR@10 (e.g., DY and Ama\_VG on the non-SASRec backbones), where direct fine-tuning edges DUL by a small margin.

\begin{table}[h]
\centering
\caption{NDCG@10 (\%) companion to Table~\ref{tab:main}, with the image upstream across four frozen
downstream architectures. \texttt{NoUp} is the ID-only downstream, \texttt{FT} is direct fine-tuning,
and \texttt{DUL} is our method. Small-tier values are mean$\pm$std over five seeds; large-tier std
rounds to $0.0$ and is omitted, as in Table~\ref{tab:main}. The best NDCG@10 for each backbone is in
\textbf{bold}. Runs are identical to Table~\ref{tab:main}; held-out probe R@1 is metric-independent
and reported there.}
\label{tab:main-ndcg}
\begin{tabular}{l ccc ccc ccc ccc}
\toprule
& \multicolumn{3}{c}{SASRec} & \multicolumn{3}{c}{BERT4Rec} & \multicolumn{3}{c}{NextItNet} & \multicolumn{3}{c}{GRU4Rec} \\
\cmidrule(lr){2-4} \cmidrule(lr){5-7} \cmidrule(lr){8-10} \cmidrule(lr){11-13}
Dataset & \texttt{NoUp} & \texttt{FT} & \texttt{DUL} & \texttt{NoUp} & \texttt{FT} & \texttt{DUL} & \texttt{NoUp} & \texttt{FT} & \texttt{DUL} & \texttt{NoUp} & \texttt{FT} & \texttt{DUL} \\
\midrule
KU      & 21.4 & 25.5\textsubscript{$\pm .2$} & \textbf{25.7}\textsubscript{$\pm .2$} & 14.6 & 22.0\textsubscript{$\pm .2$} & \textbf{22.8}\textsubscript{$\pm .1$} & 13.4 & 20.6\textsubscript{$\pm .7$} & \textbf{22.4}\textsubscript{$\pm .1$} & 12.2 & 19.0\textsubscript{$\pm 1.0$} & \textbf{22.4}\textsubscript{$\pm .1$} \\
TN      & 10.8 & 11.0\textsubscript{$\pm .1$} & \textbf{13.8}\textsubscript{$\pm .2$} & 5.7  & 10.6\textsubscript{$\pm .2$} & \textbf{11.9}\textsubscript{$\pm .1$} & 6.6  & \textbf{10.8}\textsubscript{$\pm .2$} & 10.8\textsubscript{$\pm .1$} & 3.3  & 12.7\textsubscript{$\pm .3$} & \textbf{13.7}\textsubscript{$\pm .0$} \\
DY      & 6.8  & 6.8\textsubscript{$\pm .0$} & \textbf{8.0}\textsubscript{$\pm .0$} & 2.7  & \textbf{7.2}\textsubscript{$\pm .1$} & 7.0\textsubscript{$\pm .1$} & 3.3  & \textbf{6.8}\textsubscript{$\pm .1$} & 6.4\textsubscript{$\pm .0$} & 1.4  & \textbf{7.5}\textsubscript{$\pm .1$} & 7.3\textsubscript{$\pm .1$} \\
QB      & 26.1 & 26.3\textsubscript{$\pm .1$} & \textbf{29.0}\textsubscript{$\pm .1$} & 8.1  & 21.6\textsubscript{$\pm .2$} & \textbf{25.2}\textsubscript{$\pm .1$} & 13.5 & 21.9\textsubscript{$\pm .8$} & \textbf{24.3}\textsubscript{$\pm .2$} & 1.6  & 25.5\textsubscript{$\pm .2$} & \textbf{26.7}\textsubscript{$\pm .3$} \\
Music   & 8.7  & 8.5\textsubscript{$\pm .0$} & \textbf{9.8}\textsubscript{$\pm .1$} & 6.9  & 9.2\textsubscript{$\pm .0$} & \textbf{9.9}\textsubscript{$\pm .0$} & 5.9  & 8.2\textsubscript{$\pm .2$} & \textbf{8.3}\textsubscript{$\pm .1$} & 5.7  & 8.8\textsubscript{$\pm .1$} & \textbf{9.9}\textsubscript{$\pm .0$} \\
Movie   & 5.4  & 5.3\textsubscript{$\pm .0$} & \textbf{5.9}\textsubscript{$\pm .1$} & 3.5  & 5.2\textsubscript{$\pm .1$} & \textbf{5.4}\textsubscript{$\pm .0$} & 3.1  & 4.2\textsubscript{$\pm .3$} & \textbf{4.4}\textsubscript{$\pm .0$} & 2.9  & 5.1\textsubscript{$\pm .1$} & \textbf{5.3}\textsubscript{$\pm .1$} \\
Cartoon & 5.3  & 5.2\textsubscript{$\pm .0$} & \textbf{5.7}\textsubscript{$\pm .2$} & 3.7  & 5.4\textsubscript{$\pm .1$} & \textbf{5.7}\textsubscript{$\pm .0$} & 3.5  & 4.6\textsubscript{$\pm .1$} & \textbf{4.9}\textsubscript{$\pm .0$} & 3.2  & \textbf{5.4}\textsubscript{$\pm .1$} & 5.3\textsubscript{$\pm .0$} \\
Food    & 9.5  & 9.5\textsubscript{$\pm .1$} & \textbf{10.1}\textsubscript{$\pm .5$} & 5.5  & 6.8\textsubscript{$\pm .6$} & \textbf{9.3}\textsubscript{$\pm .1$} & 4.5  & 5.3\textsubscript{$\pm .6$} & \textbf{7.3}\textsubscript{$\pm .1$} & 1.4  & 5.5\textsubscript{$\pm .1$} & \textbf{5.9}\textsubscript{$\pm .2$} \\
Dance   & 11.7 & 11.5\textsubscript{$\pm .0$} & \textbf{12.1}\textsubscript{$\pm .1$} & 8.0  & 10.1\textsubscript{$\pm .3$} & \textbf{10.9}\textsubscript{$\pm .2$} & 8.1  & 8.1\textsubscript{$\pm .1$} & \textbf{10.1}\textsubscript{$\pm .0$} & 6.2  & 10.1\textsubscript{$\pm .3$} & \textbf{10.7}\textsubscript{$\pm .1$} \\
\midrule
Ama\_MT    & 2.1 & 2.2 & \textbf{3.4} & 1.2 & 2.1 & \textbf{2.7} & 0.9 & 2.4 & \textbf{2.7} & 1.1 & 2.6 & \textbf{2.9} \\
Ama\_VG    & 3.1 & 3.2 & \textbf{3.9} & 2.7 & 3.5 & \textbf{3.6} & 2.3 & 3.5 & \textbf{3.6} & 2.6 & \textbf{3.9} & 3.8 \\
Bili\_500K & 1.1 & 1.2 & \textbf{1.4} & 0.6 & 1.1 & \textbf{1.3} & 0.6 & 0.8 & \textbf{1.0} & 0.5 & 1.1 & \textbf{1.2} \\
Bili\_2M   & 1.6 & 1.6 & \textbf{1.7} & 1.1 & 1.3 & \textbf{1.5} & 1.1 & 1.3 & \textbf{1.4} & 1.0 & 1.2 & \textbf{1.4} \\
\bottomrule
\end{tabular}
\end{table}

\section{A Modern Generative Recommender}
\label{sec:exp-hstu}
The four downstream architectures in the main experiments are classical
sequential recommenders. We further evaluate whether DUL extends to a
more recent generative recommendation architecture by using HSTU~\cite{zhai2024hstu}
as an additional frozen downstream. HSTU replaces standard softmax
attention with a pointwise, unnormalized aggregation and integrates the
attention and feed-forward computations into a gated sequential
transduction unit. We use the same experimental protocol as in the main
study: HSTU is pretrained as an ID-only next-item recommender and then
kept frozen, while the same Swin image upstream is connected through the
additive cosine interface. NoUp, Frozen, FT, and DUL are defined
identically to the main experiments. Table~\ref{tab:hstu} reports HR@10
and NDCG@10 across all thirteen datasets.

DUL generalizes consistently to this generative downstream. It
outperforms both the frozen HSTU baseline and direct upstream fine-tuning
on all thirteen datasets under both HR@10 and NDCG@10. The improvement
is not limited to a particular dataset scale or domain: the same pattern
holds across the nine small-tier datasets and all four large-tier
datasets. Direct fine-tuning, by contrast, often fails to exploit the
pretrained upstream reliably. In HR@10, FT underperforms the Frozen
upstream on nine of thirteen datasets, showing that recommendation
supervision alone can make a previously useful auxiliary representation
less effective for the frozen consumer. DUL improves over Frozen on
eleven datasets, ties on one, and trails slightly on one, while
outperforming FT in every case. These results reinforce the main finding
that effective downstream-directed steering requires controlling how the
upstream representation changes, rather than simply optimizing it more
aggressively for the recommendation objective.

The representation probe provides complementary evidence for this
mechanism. DUL retains high held-out probe R@1 across the thirteen
domains, whereas direct fine-tuning largely collapses the decodable title
information. We view this preservation not as a separate deployment
requirement, but as evidence that DUL avoids the ranker-specific
over-specialization observed under direct fine-tuning. Together with the
ranking results, the HSTU experiment shows that the benefit of
constrained upstream steering is not specific to the classical downstream
architectures used in the main evaluation, and extends to a substantially
different generative recommender.

\begin{table}[t]
  \centering
  \caption{DUL with a frozen \textbf{HSTU} generative downstream across the 13 domains. For each method we report HR@10 (\%) on the left and NDCG@10 (\%) on the right. \texttt{NoUp} is the ID-only HSTU floor; \texttt{Frozen} keeps the own-task-pretrained image encoder fixed and trains only the fusion head; \texttt{FT} is direct fine-tuning; and \texttt{DUL} is our method. Small-tier \texttt{FT} and \texttt{DUL} are mean$\pm$std over five seeds; \texttt{NoUp} and \texttt{Frozen} are single-seed, and large-tier std rounds to $0.0$ and is omitted. Best HR@10 and best NDCG@10 per row are in \textbf{bold}.}
  \label{tab:hstu}
  \begin{tabular}{l cc cc cc cc}
    \toprule
    & \multicolumn{2}{c}{\texttt{NoUp}} & \multicolumn{2}{c}{\texttt{Frozen}} & \multicolumn{2}{c}{\texttt{FT}} & \multicolumn{2}{c}{\texttt{DUL}} \\
    \cmidrule(lr){2-3} \cmidrule(lr){4-5} \cmidrule(lr){6-7} \cmidrule(lr){8-9}
    Domain & HR & NDCG & HR & NDCG & HR & NDCG & HR & NDCG \\
    \midrule
    KU      & 21.0 & 20.0 & 17.0 & 13.5 & 25.6\textsubscript{$\pm .1$} & 22.6\textsubscript{$\pm .2$} & \textbf{26.6}\textsubscript{$\pm .1$} & \textbf{23.1}\textsubscript{$\pm .0$} \\
    TN      & 18.5 & 10.4 & 19.3 & 11.3 & 19.2\textsubscript{$\pm .2$} & 10.9\textsubscript{$\pm .1$} & \textbf{22.5}\textsubscript{$\pm .1$} & \textbf{13.2}\textsubscript{$\pm .1$} \\
    DY      &  9.6 &  5.5 &  9.4 &  5.4 &  9.7\textsubscript{$\pm .1$} &  5.6\textsubscript{$\pm .1$} & \textbf{11.8}\textsubscript{$\pm .0$} & \textbf{7.1}\textsubscript{$\pm .0$} \\
    QB      & 31.2 & 25.5 & 34.3 & 27.8 & 31.3\textsubscript{$\pm .2$} & 25.8\textsubscript{$\pm .3$} & \textbf{35.0}\textsubscript{$\pm .1$} & \textbf{28.9}\textsubscript{$\pm .1$} \\
    Music   & 14.8 &  8.3 & 15.8 &  9.0 & 14.5\textsubscript{$\pm .0$} &  8.2\textsubscript{$\pm .0$} & \textbf{16.2}\textsubscript{$\pm .0$} & \textbf{9.3}\textsubscript{$\pm .0$} \\
    Movie   &  9.0 &  5.0 &  8.6 &  4.7 &  8.9\textsubscript{$\pm .0$} &  4.9\textsubscript{$\pm .0$} & \textbf{9.4}\textsubscript{$\pm .1$} & \textbf{5.2}\textsubscript{$\pm .1$} \\
    Cartoon &  9.1 &  5.0 & 10.0 & 5.5 &  9.0\textsubscript{$\pm .0$} &  4.9\textsubscript{$\pm .0$} & \textbf{10.0}\textsubscript{$\pm .1$} & 5.5\textsubscript{$\pm .0$} \\
    Food    & 13.8 &  7.3 & \textbf{14.7} &  8.0 & 13.9\textsubscript{$\pm .1$} &  7.3\textsubscript{$\pm .1$} & 14.5\textsubscript{$\pm .2$} & \textbf{8.1}\textsubscript{$\pm .1$} \\
    Dance   & 19.5 & 11.0 & 18.0 & 10.1 & 19.5\textsubscript{$\pm .0$} & 10.9\textsubscript{$\pm .0$} & \textbf{19.7}\textsubscript{$\pm .4$} & \textbf{11.6}\textsubscript{$\pm .3$} \\
    \midrule
    Ama\_MT    & 3.1 & 1.7 & 4.6 & 2.7 & 3.8 & 2.1 & \textbf{5.1} & \textbf{3.0} \\
    Ama\_VG    & 5.2 & 2.7 & 6.3 & 3.3 & 4.8 & 2.4 & \textbf{6.8} & \textbf{3.6} \\
    Bili\_500K & 1.8 & 0.9 & 2.2 & 1.1 & 1.9 & 1.0 & \textbf{2.4} & \textbf{1.2} \\
    Bili\_2M   & 2.7 & 1.4 & 3.0 & 1.5 & 2.8 & 1.4 & \textbf{3.1} & \textbf{1.6} \\
    \bottomrule
  \end{tabular}
\end{table}

\section{Additional Variants of the Frozen Upstream Baseline}
\label{app:frozen-adapter}
In the main experiments, Frozen keeps the own-task-pretrained upstream encoder fixed and pairs it with the same minimal additive interface used throughout our comparisons. To complement this baseline, we additionally examine whether the result is sensitive to the capacity of the recommendation module placed on top of a frozen upstream. Specifically, we consider two variants that keep the same upstream encoder entirely frozen while training a higher-capacity MLP adapter on its full 1024-dimensional features. The adapter produces a 64-dimensional representation and is combined with the frozen downstream using either a bounded-cosine scoring head ($A_{\mathrm{cos}}$) or an MLP interaction head ($A_{\mathrm{mlp}}$). All variants use the same downstream model, recommendation objective, optimizer, and training schedule; only the module operating on the frozen upstream features is changed.

Table~\ref{tab:frozen-adapter} shows results on the nine small-tier datasets across all four downstream architectures. The additional frozen variants can improve substantially over the minimal Frozen baseline, confirming that a more expressive recommendation module can better exploit fixed upstream features. Nevertheless, the overall comparison remains consistent with the main results: DUL attains the best or tied-best HR@10 in 35 of the 36 $(\text{downstream}, \text{dataset})$ settings. The only setting in which an adapter variant exceeds DUL is BERT4Rec on TN. The same overall pattern is observed for NDCG@10.

These results provide a complementary view of the Frozen comparison in the main text. Increasing the capacity of the recommendation module on top of a fixed upstream narrows the gap in some settings, but does not reproduce the gains obtained by directing the upstream representation itself toward the frozen downstream. Thus, our main conclusion is robust to alternative choices of the recommendation adapter used with a frozen upstream.

\begin{table}[t]
\centering
\caption{Additional variants of the frozen-upstream baseline. HR@10 (\%) on the nine small-tier datasets across four frozen downstream architectures. Frozen uses the own-task-pretrained encoder with the minimal cosine interface used in the main experiments. $A_{\mathrm{cos}}$ and $A_{\mathrm{mlp}}$ keep the same encoder frozen while training a higher-capacity MLP adapter on its full features, using a bounded-cosine or MLP-interaction scoring head, respectively. DUL directs the upstream encoder while retaining the same frozen downstream. Best results for each (downstream, dataset) pair are in bold. NDCG@10 exhibits the same overall pattern.}
\label{tab:frozen-adapter}
\resizebox{\textwidth}{!}{
\begin{tabular}{l cccc cccc cccc cccc}
\toprule
& \multicolumn{4}{c}{SASRec} & \multicolumn{4}{c}{BERT4Rec} & \multicolumn{4}{c}{NextItNet} & \multicolumn{4}{c}{GRU4Rec} \\
\cmidrule(lr){2-5} \cmidrule(lr){6-9} \cmidrule(lr){10-13} \cmidrule(lr){14-17}
Dataset & \texttt{Frozen} & \texttt{A\textsubscript{cos}} & \texttt{A\textsubscript{mlp}} & \texttt{DUL}
        & \texttt{Frozen} & \texttt{A\textsubscript{cos}} & \texttt{A\textsubscript{mlp}} & \texttt{DUL}
        & \texttt{Frozen} & \texttt{A\textsubscript{cos}} & \texttt{A\textsubscript{mlp}} & \texttt{DUL}
        & \texttt{Frozen} & \texttt{A\textsubscript{cos}} & \texttt{A\textsubscript{mlp}} & \texttt{DUL} \\
\midrule
KU      & 25.9 & 29.3 & 27.5 & \textbf{30.7} & 16.8 & 24.2 & 20.6 & \textbf{26.4} & 15.9 & 23.6 & 20.1 & \textbf{24.9} & 15.7 & 23.9 & 20.8 & \textbf{25.6} \\
TN      & 19.2 & 19.1 & 23.3 & \textbf{23.3} & 12.7 & 18.3 & \textbf{21.7} & 20.4 & 14.8 & 18.5 & 18.6 & \textbf{18.7} & 10.0 & 21.6 & 21.7 & \textbf{22.9} \\
DY      & 11.3 & 12.5 & 13.3 & \textbf{13.4} & 5.4  & 11.2 & 10.5 & \textbf{12.0} & 6.8  & 10.3 & 9.9  & \textbf{11.0} & 3.6  & 11.2 & 10.4 & \textbf{12.3} \\
QB      & 35.2 & 33.9 & 34.0 & \textbf{35.9} & 27.4 & 29.9 & 30.4 & \textbf{33.5} & 28.3 & 28.5 & 28.6 & \textbf{31.5} & 19.7 & 30.5 & 29.5 & \textbf{34.1} \\
Music   & 16.6 & 15.3 & 12.2 & \textbf{16.9} & 14.7 & 15.7 & 12.5 & \textbf{17.1} & 13.3 & 14.2 & 10.6 & \textbf{14.6} & 13.1 & 15.1 & 11.9 & \textbf{16.7} \\
Movie   & 9.3  & 10.0 & 8.7  & \textbf{10.9} & 6.7  & 9.3  & 6.6  & \textbf{10.0} & 6.6  & 8.0  & 5.2  & \textbf{8.1}  & 5.6  & 8.9  & 6.2  & \textbf{9.7} \\
Cartoon & 10.4 & 9.8  & 8.5  & \textbf{10.6} & 9.2  & 9.6  & 7.3  & \textbf{10.5} & 8.8  & 8.3  & 6.0  & \textbf{9.2}  & 8.2  & 9.6  & 6.7  & \textbf{9.8} \\
Food    & 16.2 & 18.0 & 16.3 & \textbf{18.1} & 13.1 & 15.7 & 13.1 & \textbf{16.7} & 12.1 & 12.5 & 10.8 & \textbf{13.2} & 5.7  & 9.8  & 7.9  & \textbf{11.4} \\
Dance   & 19.8 & 21.0 & 16.4 & \textbf{21.5} & 15.1 & 18.9 & 13.8 & \textbf{19.4} & 16.3 & 16.5 & 10.9 & \textbf{18.2} & 12.6 & 18.2 & 14.7 & \textbf{18.8} \\
\bottomrule
\end{tabular}
}
\end{table}

\section{Does Retraining the Downstream Help?}
\label{sec:exp-oracle}

\begin{figure}[t]
  \centering
  \includegraphics[width=0.5\columnwidth]{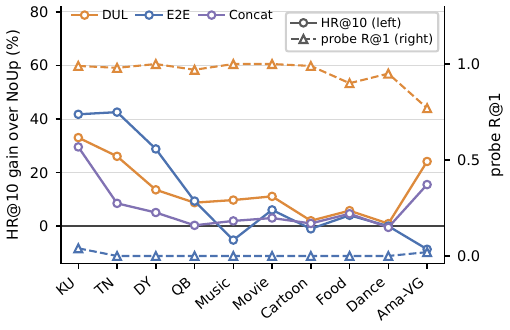}
  \vspace{-0.3cm}
  \caption{\textbf{Comparison with downstream-retraining oracles.} Oracles \texttt{E2E} and \texttt{Concat} retrain the SASRec downstream, which our setting forbids; \texttt{DUL} keeps it frozen. Circles (left): HR@10 gain over \texttt{NoUp}; triangles (right): probe R@1 for \texttt{DUL} and \texttt{E2E}. Seed-1.}
  \Description{Line chart across ten domains. E2E exceeds DUL in HR@10 gain on KU, TN, DY, and QB. Probe R@1 stays between 0.77 and 1.00 for DUL and at or below 0.04 for E2E.}
  \label{fig:oracle}
\end{figure}

To test whether keeping the ranker frozen sacrifices accuracy, we compare DUL against oracles that \emph{retrain} the SASRec downstream jointly with the upstream, which our deployment setting forbids. Each is warm-started from the deployed ranker and keeps DUL's additive interface and schedule; only the downstream is unfrozen in the directed phase. We consider E2E (unfreeze the ranker, recommendation loss only) and Concat, a deeper-integration reference that retrains the ranker to consume a frozen DUL item feature. These retrain the serving-critical ranker and act only as upper-bound references. Figure~\ref{fig:oracle} reports each method's HR@10 gain over NoUp and its held-out probe R@1.

\noindent Two conclusions follow. First, \emph{unfreezing the ranker does not restore reusability}: naive E2E collapses the probe to $\le\!0.04$ on every domain, whereas frozen-downstream DUL keeps it at $0.77$--$1.00$---retraining the ranker is no substitute for anchoring the upstream. Second, it \emph{does not buy ranking}: E2E exceeds DUL only on the four small, dense domains where the frozen ranker is weakest (KU, TN, DY, QB) and trails it elsewhere, falling below even NoUp at scale (Ama\_VG); the deeper-integration Concat stays at or below DUL on all ten domains.\footnote{Concat retrains the ranker with its native objective (binary cross-entropy with one sampled negative), weaker than DUL's in-batch softmax; even so, a fully retrained ranker equipped with the DUL feature does not surpass the frozen additive interface.} This echoes NineRec, whose end-to-end image recommender loses to a plain ID model on five of nine domains at $100$--$1000\times$ the training compute~\cite{zhang2024ninerec}. Freezing the ranker thus costs essentially no ranking quality while avoiding a costly, unstable retraining and uniquely preserving a reusable upstream (Section~\ref{sec:exp-reuse}).

\section{Theoretical Analysis of Anchored Upstream Adaptation}
\label{sec:supp-theory}

This section provides a theoretical analysis of how DUL preserves a
reusable upstream representation during downstream-directed training.
We first establish geometric and semantic properties that follow
directly from the anchoring objectives. We then derive stronger
stability, generalization, and cross-consumer reuse results under
additional assumptions. These results characterize how anchoring
controls representation drift and adaptation capacity; they do not
claim that DUL necessarily achieves lower recommendation risk than
unconstrained fine-tuning.

\subsection{Setup and Notation}
\label{sec:supp-theory-setup}

Let $\mathbf z_v^0,\mathbf z_v\in\mathbb R^d$
denote the own-task-pretrained and adapted representations of item
$v$, respectively. We define their normalized directions as
\[
\bar{\mathbf z}_v^0
:=
\frac{\mathbf z_v^0}{\|\mathbf z_v^0\|},
\qquad
\bar{\mathbf z}_v
:=
\frac{\mathbf z_v}{\|\mathbf z_v\|}.
\]
The directional drift of item $v$ is
\[
\delta_v
:=
1-\cos(\mathbf z_v,\mathbf z_v^0)
=
1-\langle \bar{\mathbf z}_v,\bar{\mathbf z}_v^0\rangle.
\]

The geometric loss used by DUL is the minibatch empirical average of
$\delta_v$. We denote the corresponding population geometric deviation by
\[
\Delta_{\mathrm{geo}}(E,E_0)
:=
\mathbb{E}_{v\sim\mathcal V}[\delta_v],
\]
where $\mathcal V$ denotes the item distribution. Thus, the geometric
constraint in the main formulation requires
\[
\Delta_{\mathrm{geo}}(E,E_0)\le \epsilon_{\mathrm{geo}},
\]
where $\epsilon_{\mathrm{geo}}$ is the allowed geometric-deviation budget.

Consistent with the implementation of DUL, each item representation is
normalized before constructing the user representation. Specifically,
\[
\mathbf h_u
=
\frac{1}{|H_u|}
\sum_{v'\in H_u}\bar{\mathbf z}_{v'},
\qquad
\mathbf h_u^0
=
\frac{1}{|H_u|}
\sum_{v'\in H_u}\bar{\mathbf z}_{v'}^0.
\]
The resulting upstream scores are
\[
r_E(u,v)
=
\cos(\mathbf h_u,\bar{\mathbf z}_v),
\qquad
r_{E^0}(u,v)
=
\cos(\mathbf h_u^0,\bar{\mathbf z}_v^0).
\]

\subsection{Geometric Stability}
\label{sec:supp-geometry}

We first analyze the geometric anchor itself. The following result
shows that controlling the directional drift of individual items also
controls distortion of pairwise relationships in the representation
space.

\begin{lemma}[Pairwise geometric stability]
\label{lem:pairwise-geometry}
For any two items $v$ and $w$,
\[
\left|
\cos(\mathbf z_v,\mathbf z_w)
-
\cos(\mathbf z_v^0,\mathbf z_w^0)
\right|
\le
\sqrt{2\delta_v}
+
\sqrt{2\delta_w}.
\]
Consequently, if $v$ and $w$ are independently drawn from $\mathcal V$
and
\[
\Delta_{\mathrm{geo}}(E,E_0)\le \epsilon_{\mathrm{geo}},
\]
then
\[
\mathbb{E}_{v,w\sim\mathcal V}
\left[
\left|
\cos(\mathbf z_v,\mathbf z_w)
-
\cos(\mathbf z_v^0,\mathbf z_w^0)
\right|
\right]
\le
2\sqrt{2\epsilon_{\mathrm{geo}}}.
\]
\end{lemma}

\begin{proof}
For the normalized representations,
\[
\|\bar{\mathbf z}_v-\bar{\mathbf z}_v^0\|^2
=
2
-
2
\left\langle
\bar{\mathbf z}_v,\bar{\mathbf z}_v^0
\right\rangle
=
2\delta_v,
\]
and therefore
\[
\|\bar{\mathbf z}_v-\bar{\mathbf z}_v^0\|
=
\sqrt{2\delta_v}.
\]
Since cosine similarity is the inner product between normalized
vectors,
\begin{align*}
&
\left|
\cos(\mathbf z_v,\mathbf z_w)
-
\cos(\mathbf z_v^0,\mathbf z_w^0)
\right|
\\
&=
\left|
\left\langle
\bar{\mathbf z}_v,\bar{\mathbf z}_w
\right\rangle
-
\left\langle
\bar{\mathbf z}_v^0,\bar{\mathbf z}_w^0
\right\rangle
\right|
\\
&=
\left|
\left\langle
\bar{\mathbf z}_v-\bar{\mathbf z}_v^0,
\bar{\mathbf z}_w
\right\rangle
+
\left\langle
\bar{\mathbf z}_v^0,
\bar{\mathbf z}_w-\bar{\mathbf z}_w^0
\right\rangle
\right|
\\
&\le
\|\bar{\mathbf z}_v-\bar{\mathbf z}_v^0\|
+
\|\bar{\mathbf z}_w-\bar{\mathbf z}_w^0\|,
\end{align*}
where the last step follows from the triangle inequality and
Cauchy--Schwarz. Substituting the directional drifts proves the first
claim.

Taking expectations and applying Jensen's inequality gives
\[
\mathbb E_v[\sqrt{\delta_v}]
\le
\sqrt{\mathbb E_v[\delta_v]}
\le
\sqrt{\varepsilon_{\mathrm{geo}}},
\]
which yields the second claim.
\end{proof}

Lemma~\ref{lem:pairwise-geometry} implies that the geometric anchor
controls not only individual representation drift but also the
pairwise organization of the representation space. In particular,
pairwise relationships with a sufficiently large pretrained margin
cannot be reversed by small directional perturbations.

\begin{corollary}[Preservation of pairwise ordering]
\label{cor:pairwise-ordering}
Consider an item $v$ and two candidate items $a$ and $b$. Define their
pretrained similarity margin with respect to $v$ as
\[
\Delta_0
:=
\cos(\mathbf z_v^0,\mathbf z_a^0)
-
\cos(\mathbf z_v^0,\mathbf z_b^0).
\]
If
\[
\Delta_0
>
2\sqrt{2\delta_v}
+
\sqrt{2\delta_a}
+
\sqrt{2\delta_b},
\]
then
\[
\cos(\mathbf z_v,\mathbf z_a)
>
\cos(\mathbf z_v,\mathbf z_b).
\]
In particular, if
$\delta_v,\delta_a,\delta_b\le\varepsilon$, the ordering is preserved
whenever
\[
\Delta_0>4\sqrt{2\varepsilon}.
\]
\end{corollary}

\begin{proof}
By Lemma~\ref{lem:pairwise-geometry},
\[
\cos(\mathbf z_v,\mathbf z_a)
\ge
\cos(\mathbf z_v^0,\mathbf z_a^0)
-
\sqrt{2\delta_v}
-
\sqrt{2\delta_a},
\]
and
\[
\cos(\mathbf z_v,\mathbf z_b)
\le
\cos(\mathbf z_v^0,\mathbf z_b^0)
+
\sqrt{2\delta_v}
+
\sqrt{2\delta_b}.
\]
Subtracting the second inequality from the first gives
\begin{align*}
&
\cos(\mathbf z_v,\mathbf z_a)
-
\cos(\mathbf z_v,\mathbf z_b)
\\
&\ge
\Delta_0
-
2\sqrt{2\delta_v}
-
\sqrt{2\delta_a}
-
\sqrt{2\delta_b}.
\end{align*}
The stated condition makes the right-hand side strictly positive.
\end{proof}

These results formalize the geometric interpretation of DUL. A small
geometric loss constrains downstream-directed training to remain a
controlled deformation of the pretrained representation space,
rather than allowing recommendation supervision to arbitrarily
reconstruct its pairwise structure.

\subsection{Semantic Stability from the Own-Task Anchor}
\label{sec:supp-semantic}

The semantic anchor preserves a complementary aspect of the upstream
representation. Whereas the geometric anchor limits structural
distortion, the semantic objective maintains discrimination with
respect to the upstream's original semantic targets.

For the image upstream, let
\[
a_{n,m}
:=
\cos(\mathbf q_n,\mathbf t_m),
\]
where $\mathbf q_n=C_\psi(\mathbf z_n)$ is the projected image
representation and $\mathbf t_m$ is the fixed title representation.
For a minibatch containing at least two examples, the per-example
InfoNCE loss is
\[
\ell_n^{\mathrm{sem}}
=
-\log
\frac{
\exp(a_{n,n}/\rho)
}{
\sum_m \exp(a_{n,m}/\rho)
},
\]
where $\rho>0$ is the temperature.

\begin{proposition}[Semantic separation induced by InfoNCE]
\label{prop:semantic-separation}
For every in-batch negative target $m\neq n$,
\[
a_{n,n}-a_{n,m}
\ge
-\rho
\log
\left(
e^{\ell_n^{\mathrm{sem}}}-1
\right).
\]
In particular, if
\[
\ell_n^{\mathrm{sem}}<\log 2,
\]
then
\[
a_{n,n}>a_{n,m}
\qquad
\text{for every }m\neq n.
\]
\end{proposition}

\begin{proof}
Rearranging the InfoNCE objective gives
\[
e^{\ell_n^{\mathrm{sem}}}
=
1+
\sum_{j\neq n}
\exp
\left(
\frac{a_{n,j}-a_{n,n}}{\rho}
\right),
\]
and hence
\[
e^{\ell_n^{\mathrm{sem}}}-1
=
\sum_{j\neq n}
\exp
\left(
\frac{a_{n,j}-a_{n,n}}{\rho}
\right).
\]
Each term in the sum is nonnegative. Therefore, for every $m\neq n$,
\[
\exp
\left(
\frac{a_{n,m}-a_{n,n}}{\rho}
\right)
\le
e^{\ell_n^{\mathrm{sem}}}-1.
\]
Taking logarithms and rearranging gives
\[
a_{n,n}-a_{n,m}
\ge
-\rho
\log
\left(
e^{\ell_n^{\mathrm{sem}}}-1
\right).
\]
If $\ell_n^{\mathrm{sem}}<\log 2$, then
$e^{\ell_n^{\mathrm{sem}}}-1<1$, so the right-hand side is strictly
positive.
\end{proof}

Proposition~\ref{prop:semantic-separation} shows that a sufficiently
small semantic loss guarantees positive separation between the paired
semantic target and every in-batch negative. Thus,
$\mathcal L_{\mathrm{sem}}$ and $\mathcal L_{\mathrm{geo}}$ preserve
different properties of the upstream: the former maintains own-task
discrimination, whereas the latter limits distortion of the
representation geometry.

\subsection{From Representation Stability to Score Stability}
\label{sec:supp-score-stability}

The previous results describe properties that follow directly from
the anchoring objectives. We next consider a stronger uniform
condition that allows us to control the recommendation score itself.

\begin{assumption}[Uniform directional stability]
\label{asm:uniform-drift}
There exists $\varepsilon\ge0$ such that, for every item $v$,
\[
1-\cos(\mathbf z_v,\mathbf z_v^0)
\le
\varepsilon.
\]
\end{assumption}

This assumption is stronger than minimizing the empirical average
geometric loss used by DUL. We use it only for the theoretical
extension below.

Because the user representation is an average of unit vectors, its
norm can become small if the directions in a history cancel each
other. We therefore exclude such degenerate histories.

\begin{assumption}[User coherence]
\label{asm:user-coherence}
There exists $\gamma>0$ such that, for every user $u$ under
consideration,
\[
\|\mathbf h_u\|\ge\gamma,
\qquad
\|\mathbf h_u^0\|\ge\gamma.
\]
\end{assumption}

\begin{lemma}[Stability of the upstream score]
\label{lem:score-stability}
Under Assumptions~\ref{asm:uniform-drift}
and~\ref{asm:user-coherence}, for every user-item pair $(u,v)$,
\[
\left|
r_E(u,v)-r_{E^0}(u,v)
\right|
\le
D(\varepsilon),
\]
where
\[
D(\varepsilon)
:=
\left(
1+\frac{2}{\gamma}
\right)
\sqrt{2\varepsilon}.
\]
\end{lemma}

\begin{proof}
Assumption~\ref{asm:uniform-drift} implies
\[
\|\bar{\mathbf z}_v-\bar{\mathbf z}_v^0\|
\le
\sqrt{2\varepsilon}
\qquad
\text{for every }v.
\]
Using the normalized mean-pooling definition,
\begin{align*}
\|\mathbf h_u-\mathbf h_u^0\|
&=
\left\|
\frac{1}{|H_u|}
\sum_{v'\in H_u}
\left(
\bar{\mathbf z}_{v'}
-
\bar{\mathbf z}_{v'}^0
\right)
\right\|
\\
&\le
\frac{1}{|H_u|}
\sum_{v'\in H_u}
\left\|
\bar{\mathbf z}_{v'}
-
\bar{\mathbf z}_{v'}^0
\right\|
\\
&\le
\sqrt{2\varepsilon}.
\end{align*}

For any nonzero vectors $\mathbf x$ and $\mathbf y$,
\[
\left\|
\frac{\mathbf x}{\|\mathbf x\|}
-
\frac{\mathbf y}{\|\mathbf y\|}
\right\|
\le
\frac{
2\|\mathbf x-\mathbf y\|
}{
\min\{\|\mathbf x\|,\|\mathbf y\|\}
}.
\]
Therefore, Assumption~\ref{asm:user-coherence} gives
\[
\left\|
\frac{\mathbf h_u}{\|\mathbf h_u\|}
-
\frac{\mathbf h_u^0}{\|\mathbf h_u^0\|}
\right\|
\le
\frac{2\sqrt{2\varepsilon}}{\gamma}.
\]

Finally,
\begin{align*}
&
\left|
r_E(u,v)-r_{E^0}(u,v)
\right|
\\
&=
\left|
\left\langle
\frac{\mathbf h_u}{\|\mathbf h_u\|},
\bar{\mathbf z}_v
\right\rangle
-
\left\langle
\frac{\mathbf h_u^0}{\|\mathbf h_u^0\|},
\bar{\mathbf z}_v^0
\right\rangle
\right|
\\
&\le
\left\|
\frac{\mathbf h_u}{\|\mathbf h_u\|}
-
\frac{\mathbf h_u^0}{\|\mathbf h_u^0\|}
\right\|
+
\|\bar{\mathbf z}_v-\bar{\mathbf z}_v^0\|
\\
&\le
\left(
1+\frac{2}{\gamma}
\right)
\sqrt{2\varepsilon},
\end{align*}
where the first inequality follows from the triangle inequality and
Cauchy--Schwarz.
\end{proof}

Lemma~\ref{lem:score-stability} provides the key bridge from
representation anchoring to downstream behavior. Under uniform
directional stability, normalized mean pooling propagates bounded
item-level drift to the user representation, which in turn bounds
the change in the auxiliary recommendation score.

\subsection{Generalization Under Anchored Adaptation}
\label{sec:supp-generalization}

We next use Lemma~\ref{lem:score-stability} to derive a
stability-based statistical generalization bound. This analysis
requires stronger assumptions than the training objective itself.

A training example is denoted by
\[
\xi=(u,v^+,v^-_1,\ldots,v^-_K),
\]
consisting of a user, one positive item, and $K$ sampled negatives.
For the analysis in this subsection, we assume that these tuples are
i.i.d.\ draws from a distribution $\mathcal D$. This abstraction
removes the within-batch dependence introduced by practical in-batch
negative sampling.

For a given encoder $E$ and fusion scale $\tau$, let
$S_{E,\tau}(\xi)\in\mathbb R^{K+1}$ denote the vector of fused logits
\[
s_{E,\tau}(u,v)
=
d(u,v)+\tau r_E(u,v),
\]
where $d(u,v)$ is the frozen downstream score. Let $\ell$ denote
sampled-softmax cross-entropy, and define
\[
R(E,\tau)
=
\mathbb E_{\xi\sim\mathcal D}
\left[
\ell(S_{E,\tau}(\xi))
\right],
\]
and
\[
\widehat R_n(E,\tau)
=
\frac{1}{n}
\sum_{i=1}^{n}
\ell(S_{E,\tau}(\xi_i)).
\]

\begin{assumption}[Bounded fusion scale and frozen logits]
\label{asm:bounded-score}
The fusion scale satisfies
\[
0\le\tau\le\tau_{\max},
\]
and there exists $D_{\max}<\infty$ such that
\[
|d(u,v)|\le D_{\max}
\]
for all user-item pairs under consideration.
\end{assumption}

The sampled-softmax cross-entropy is $L_\ell=2$ Lipschitz with respect
to the $\ell_\infty$ norm of its logit vector. Under
Assumption~\ref{asm:bounded-score}, since
$r_E(u,v)\in[-1,1]$, every fused logit satisfies
\[
|s_{E,\tau}(u,v)|
\le
D_{\max}+\tau_{\max}.
\]
Consequently, the sampled-softmax loss is bounded as
\[
0\le\ell(S_{E,\tau}(\xi))\le M,
\]
where
\[
M
:=
\log(K+1)
+
2(D_{\max}+\tau_{\max}).
\]

\begin{theorem}[Generalization under uniformly bounded drift]
\label{thm:generalization}
Suppose Assumptions~\ref{asm:uniform-drift},
\ref{asm:user-coherence}, and~\ref{asm:bounded-score} hold.
Then there exists a universal constant $C>0$ such that, with
probability at least $1-\delta$ over $n$ i.i.d.\ training examples,
simultaneously for all admissible encoders $E$ and
$\tau\in[0,\tau_{\max}]$,
\[
R(E,\tau)
\le
\widehat R_n(E,\tau)
+
2L_\ell\tau_{\max}D(\varepsilon)
+
\frac{
C L_\ell\tau_{\max}
}{
\sqrt n
}
+
M
\sqrt{
\frac{\log(1/\delta)}{2n}
}.
\]
\end{theorem}

\begin{proof}
Consider the loss class
\[
\mathcal F
=
\left\{
\xi
\mapsto
\ell(S_{E,\tau}(\xi))
:
E\in\mathcal E_{\varepsilon},
\;
0\le\tau\le\tau_{\max}
\right\},
\]
where $\mathcal E_{\varepsilon}$ denotes the class of encoders
satisfying Assumptions~\ref{asm:uniform-drift}
and~\ref{asm:user-coherence}.

For any admissible $(E,\tau)$, add and subtract the loss produced by
the pretrained encoder $E^0$ at the same fusion scale:
\[
\ell(S_{E,\tau}(\xi))
=
\ell(S_{E^0,\tau}(\xi))
+
g_{E,\tau}(\xi),
\]
where
\[
g_{E,\tau}(\xi)
:=
\ell(S_{E,\tau}(\xi))
-
\ell(S_{E^0,\tau}(\xi)).
\]

By Lemma~\ref{lem:score-stability}, each fused-logit coordinate
changes by at most
\[
\tau_{\max}D(\varepsilon).
\]
Since $\ell$ is $L_\ell$-Lipschitz under the $\ell_\infty$ norm,
\[
|g_{E,\tau}(\xi)|
\le
L_\ell\tau_{\max}D(\varepsilon)
\]
uniformly over $\xi$, $E$, and $\tau$. Hence the Rademacher complexity
of the perturbation class is at most
\[
L_\ell\tau_{\max}D(\varepsilon).
\]

It remains to control the reference class
\[
\mathcal F_0
=
\left\{
\xi\mapsto
\ell(S_{E^0,\tau}(\xi))
:
0\le\tau\le\tau_{\max}
\right\}.
\]
For $\tau,\tau'\in[0,\tau_{\max}]$, every logit coordinate changes by
at most $|\tau-\tau'|$, because
$|r_{E^0}(u,v)|\le1$. Therefore,
\[
\left|
\ell(S_{E^0,\tau}(\xi))
-
\ell(S_{E^0,\tau'}(\xi))
\right|
\le
L_\ell|\tau-\tau'|.
\]
Thus $\mathcal F_0$ is a one-dimensional Lipschitz class, and its
Rademacher complexity satisfies
\[
\mathfrak R_n(\mathcal F_0)
\le
\frac{
C_0 L_\ell\tau_{\max}
}{
\sqrt n
}
\]
for a universal constant $C_0$.

Combining the reference and perturbation classes yields
\[
\mathfrak R_n(\mathcal F)
\le
L_\ell\tau_{\max}D(\varepsilon)
+
\frac{
C_0 L_\ell\tau_{\max}
}{
\sqrt n
}.
\]
Applying the standard Rademacher generalization inequality for losses
bounded by $M$ gives the stated result, after absorbing universal
constants into $C$.
\end{proof}

Theorem~\ref{thm:generalization} gives a capacity-control
interpretation of geometric anchoring under the stronger uniform
stability assumptions. In particular, the anchor-dependent term
depends on the allowed representation drift $D(\varepsilon)$ rather
than explicitly on the number of parameters in the upstream encoder
or the architecture of the frozen downstream. The result should be
interpreted as a stability bound rather than a consistency guarantee:
for fixed $\varepsilon$, the term $D(\varepsilon)$ does not vanish as
$n$ grows.

\begin{corollary}[Bounded downside relative to the frozen ranker]
\label{cor:bounded-downside}
Suppose an adapted solution $(\widehat E,\widehat\tau)$ satisfies
\[
\widehat R_n(\widehat E,\widehat\tau)
\le
\widehat R_n^{\mathrm{NoUp}},
\]
where $\mathrm{NoUp}$ denotes the frozen ranker with $\tau=0$.
Under the assumptions of Theorem~\ref{thm:generalization}, with
probability at least $1-\delta$,
\[
R(\widehat E,\widehat\tau)
\le
R^{\mathrm{NoUp}}
+
2L_\ell\tau_{\max}D(\varepsilon)
+
\frac{
C L_\ell\tau_{\max}
}{
\sqrt n
}
+
2M
\sqrt{
\frac{\log(2/\delta)}{2n}
},
\]
for a universal constant $C>0$.
\end{corollary}

\begin{proof}
Apply Theorem~\ref{thm:generalization} with confidence parameter
$\delta/2$ to $(\widehat E,\widehat\tau)$. By assumption,
\[
\widehat R_n(\widehat E,\widehat\tau)
\le
\widehat R_n^{\mathrm{NoUp}}.
\]
Since $\mathrm{NoUp}$ is a fixed predictor whose loss is bounded by
$M$, Hoeffding's inequality gives, with probability at least
$1-\delta/2$,
\[
\widehat R_n^{\mathrm{NoUp}}
\le
R^{\mathrm{NoUp}}
+
M
\sqrt{
\frac{\log(2/\delta)}{2n}
}.
\]
Combining the two events with a union bound proves the result, after
absorbing universal constants into $C$.
\end{proof}

Corollary~\ref{cor:bounded-downside} should not be interpreted as a
strict no-harm guarantee. Rather, it shows that under the stated
conditions, an empirically non-worse anchored solution has a bounded
population-level downside relative to the untouched frozen ranker.

\subsection{Cross-Consumer Reuse}
\label{sec:supp-reuse-theory}

The same stability argument provides a theoretical interpretation of
cross-consumer reuse. Consider another frozen downstream consumer
$B$, with frozen logit $b(u,v)$, that uses the adapted upstream
through the same additive interface:
\[
s_B(u,v)
=
b(u,v)
+
\kappa r_E(u,v),
\qquad
0\le\kappa\le\kappa_{\max}.
\]
Let $R_B(E,\kappa)$ denote its population risk under a loss that is
$L_B$-Lipschitz with respect to the $\ell_\infty$ norm of its fused
logit vector.

\begin{theorem}[Reuse stability across frozen consumers]
\label{thm:reuse-stability}
Suppose an adapted encoder $\widehat E$ satisfies
Assumptions~\ref{asm:uniform-drift}
and~\ref{asm:user-coherence}. Then the following hold.

\textnormal{(i)} For any frozen consumer $B$ and any
$\kappa\in[0,\kappa_{\max}]$,
\[
\left|
R_B(\widehat E,\kappa)
-
R_B(E^0,\kappa)
\right|
\le
L_B\kappa_{\max}D(\varepsilon).
\]

\textnormal{(ii)} Suppose that a reuse dataset of $n_B$ i.i.d.\
examples is independent of the data used to obtain $\widehat E$, and
that $\widehat\kappa$ minimizes the empirical reuse risk over
$[0,\kappa_{\max}]$. If the reuse loss is bounded by $M_B$, then with
probability at least $1-\delta$,
\[
R_B(\widehat E,\widehat\kappa)
\le
\inf_{\kappa\in[0,\kappa_{\max}]}
R_B(E^0,\kappa)
+
L_B\kappa_{\max}D(\varepsilon)
+
\frac{
C L_B\kappa_{\max}
}{
\sqrt{n_B}
}
+
2M_B
\sqrt{
\frac{\log(2/\delta)}{2n_B}
},
\]
for a universal constant $C>0$.
\end{theorem}

\begin{proof}
For Part~\textnormal{(i)}, Lemma~\ref{lem:score-stability} gives
\[
\left|
r_{\widehat E}(u,v)
-
r_{E^0}(u,v)
\right|
\le
D(\varepsilon).
\]
Thus each fused-logit coordinate changes by at most
$\kappa_{\max}D(\varepsilon)$. Lipschitzness of the reuse loss
therefore gives
\[
\left|
\ell_B(S_{\widehat E,\kappa})
-
\ell_B(S_{E^0,\kappa})
\right|
\le
L_B\kappa_{\max}D(\varepsilon).
\]
Taking expectations proves Part~\textnormal{(i)}.

For Part~\textnormal{(ii)}, condition on the already learned encoder
$\widehat E$. The reuse function class is then indexed only by the
scalar $\kappa\in[0,\kappa_{\max}]$. As in
Theorem~\ref{thm:generalization}, this one-dimensional Lipschitz class
satisfies a uniform deviation bound of the form
\[
\sup_{\kappa\in[0,\kappa_{\max}]}
\left|
R_B(\widehat E,\kappa)
-
\widehat R_B(\widehat E,\kappa)
\right|
\le
\Gamma_B
\]
with probability at least $1-\delta$, where
\[
\Gamma_B
\le
\frac{
C_0 L_B\kappa_{\max}
}{
\sqrt{n_B}
}
+
M_B
\sqrt{
\frac{\log(2/\delta)}{2n_B}
}.
\]
Since $\widehat\kappa$ minimizes empirical reuse risk,
\[
R_B(\widehat E,\widehat\kappa)
\le
\inf_{\kappa}
R_B(\widehat E,\kappa)
+
2\Gamma_B.
\]
Part~\textnormal{(i)} holds uniformly over $\kappa$, and therefore
\[
\inf_{\kappa}
R_B(\widehat E,\kappa)
\le
\inf_{\kappa}
R_B(E^0,\kappa)
+
L_B\kappa_{\max}D(\varepsilon).
\]
Combining these inequalities and absorbing universal constants proves
Part~\textnormal{(ii)}.
\end{proof}

Theorem~\ref{thm:reuse-stability} bounds the loss of reusability caused
by anchored adaptation. The bound is agnostic to the architecture of
the new frozen consumer: as long as it uses the same bounded additive
interface, a stable upstream representation produces a controlled
change in its auxiliary signal. Importantly, the theorem does not
claim that the adapted upstream must outperform the generic
pretrained upstream for every new consumer. The empirical reuse gains
reported in Section~\ref{sec:exp-reuse} instead indicate that the
downstream-directed update can additionally capture useful structure
that transfers across consumers.

\subsection{Anchored Adaptation as a Constrained Objective}

The preceding results also motivate the constrained formulation used in
the main text. Conceptually, downstream-directed training seeks to improve
recommendation while limiting semantic and geometric departure from the
own-task-pretrained upstream:
\[
\min_{E,F_\phi} \mathcal{L}_{\mathrm{rec}}
\quad
\text{subject to}
\quad
\Delta_{\mathrm{sem}}(E,E_0) \le \epsilon_{\mathrm{sem}},
\qquad
\Delta_{\mathrm{geo}}(E,E_0) \le \epsilon_{\mathrm{geo}}.
\]

For the geometric constraint, the population deviation is directly
measured by the directional drift,
\[
\Delta_{\mathrm{geo}}(E,E_0)
=
\mathbb{E}_{v}
\left[
1-\cos(\mathbf z_v,\mathbf z_v^0)
\right],
\]
whose minibatch estimator is $\mathcal{L}_{\mathrm{geo}}$.
For the semantic constraint, $\Delta_{\mathrm{sem}}$ represents
degradation of the upstream own-task capability relative to its
pretrained state. In the image instantiation, this can be expressed
through the increase in semantic risk relative to $E_0$; since the
pretrained reference risk is constant, penalizing this degradation is
optimization-equivalent, up to an additive constant, to retaining
$\mathcal{L}_{\mathrm{sem}}$ during training.

DUL therefore optimizes the practical soft-penalty objective
\[
\mathcal{L}_{\mathrm{DUL}}
=
\mathcal{L}_{\mathrm{rec}}
+
\lambda_{\mathrm{sem}}\mathcal{L}_{\mathrm{sem}}
+
\lambda_{\mathrm{geo}}\mathcal{L}_{\mathrm{geo}}.
\]

The penalty terms should be viewed as practical surrogates for restricting
the feasible adaptation region rather than as establishing an exact
correspondence between particular penalty weights and constrained optima.
Such an equivalence need not hold for the underlying non-convex
neural-network optimization problem.

Taken together, the analysis separates the roles of the three training
signals. The recommendation objective determines the downstream-directed
update; the semantic anchor limits degradation of own-task discrimination;
and the geometric anchor limits distortion of the pretrained
representation. Under stronger uniform-stability assumptions, this
representation control further induces bounded changes in the auxiliary
recommendation score, yielding parameter-count-independent stability
terms in the generalization and cross-consumer reuse analyses.

\subsection{Scope of the Analysis}
\label{sec:supp-theory-scope}

We finally clarify the scope of the theoretical results. The geometric
and semantic results in
Sections~\ref{sec:supp-geometry}--\ref{sec:supp-semantic} directly
characterize the quantities optimized by the two DUL anchors. The
score-stability, generalization, and reuse results additionally assume
uniform directional stability and non-degenerate pooled user
representations. Uniform stability is stronger than the minibatch
average constraint imposed by $\mathcal L_{\mathrm{geo}}$ in
practice, and the statistical analysis further adopts i.i.d.\ sampled
training tuples for tractability.

Accordingly, these results should be viewed as a theoretical
characterization of the preservation mechanism induced by DUL rather
than a guarantee that DUL must outperform unconstrained fine-tuning on
a particular ranking metric. Empirically, the generalization and reuse
experiments complement the analysis by showing that the representation
structure retained by anchoring remains useful across upstream
modalities, downstream consumers, and reuse settings.

\end{document}